\documentclass[aps,prb,english,reprint,preprintnumbers,superscriptaddress,amsmath,amssymb,bibnotes,longbibliography]{revtex4-2}
\usepackage{graphicx}
\usepackage{dcolumn}
\usepackage{epstopdf}
\usepackage{bm}
\usepackage{flushend}
\usepackage{booktabs}
\usepackage{float}
\usepackage{makecell}
\usepackage[pdfstartview=FitH, CJKbookmarks=true, bookmarksnumbered=true, bookmarksopen=true, colorlinks, pdfborder=001, linkcolor=blue, anchorcolor=blue, citecolor=blue,urlcolor=blue,breaklinks]{hyperref}
\usepackage[mathlines]{lineno}
\newcommand{\ys}[1]{\textcolor{black}{#1}}
\begin{document}
	
\title{Superstructures and magnetic orders in heavily Cu-substituted (Fe$_{1-x}$Cu$_x$)$_{1+y}$Te}

\author{Saizheng Cao}
\affiliation{Center for Correlated Matter and School of Physics, Zhejiang University, Hangzhou 310058, China}

\author{Xin Ma}
\affiliation{Center for Correlated Matter and School of Physics, Zhejiang University, Hangzhou 310058, China}

\author{Dongsheng Yuan}
\affiliation{Materials Science Division, Lawrence Berkeley National Lab, Berkeley, California 94720, USA}

\author{Zhen Tao}
\affiliation{Center for Advanced Quantum Studies, Applied Optics Beijing Area Major Laboratory, and Department of Physics, Beijing Normal University, Beijing, China}

\author{Xiang Chen}
\affiliation{Physics Department, University of California, Berkeley, California 94720, USA}
\affiliation{Materials Science Division, Lawrence Berkeley National Lab, Berkeley, California 94720, USA}

\author{Yu He}
\affiliation{Department of Applied Physics, Yale University, New Haven, Connecticut 06511, USA}
\affiliation{Physics Department, University of California, Berkeley, California 94720, USA}
\affiliation{Materials Science Division, Lawrence Berkeley National Lab, Berkeley, California 94720, USA}

\author{Patrick N. Valdivia}
\affiliation{Physics Department, University of California, Berkeley, California 94720, USA}
\affiliation{Materials Science Division, Lawrence Berkeley National Lab, Berkeley, California 94720, USA}

\author{Shan Wu}
\affiliation{Physics Department, University of California, Berkeley, California 94720, USA}
\affiliation{Materials Science Division, Lawrence Berkeley National Lab, Berkeley, California 94720, USA}

\author{Hang Su}
\affiliation{Center for Correlated Matter and School of Physics, Zhejiang University, Hangzhou 310058, China}

\author{Wei Tian}
\affiliation{Neutron Scattering Division, Oak Ridge National Laboratory, Oak Ridge, Tennessee 37831, USA}

\author{Adam A. Aczel}
\affiliation{Neutron Scattering Division, Oak Ridge National Laboratory, Oak Ridge, Tennessee 37831, USA}

\author{Yaohua Liu}
\affiliation{Neutron Scattering Division, Oak Ridge National Laboratory, Oak Ridge, Tennessee 37831, USA}
\affiliation{Second Target Station, Oak Ridge National Laboratory, Oak Ridge, Tennessee 37831, USA}

\author{Xiaoping Wang}
\affiliation{Neutron Scattering Division, Oak Ridge National Laboratory, Oak Ridge, Tennessee 37831, USA}

\author{Zhijun Xu}
\affiliation{NIST Center for Neutron Research, National Institute of Standards and Technology, Gaithersburg, Maryland 20899, USA}
\affiliation{Department of Materials Science and Engineering, University of Maryland, College Park, Maryland 20742, USA}

\author{Huiqiu Yuan}
\affiliation{Center for Correlated Matter and School of Physics, Zhejiang University, Hangzhou 310058, China}

\author{Edith Bourret-Courchesne}
\affiliation{Materials Science Division, Lawrence Berkeley National Lab, Berkeley, California 94720, USA}


\author{Chao Cao}
\affiliation{Center for Correlated Matter and School of Physics, Zhejiang University, Hangzhou 310058, China}

\author{Xingye Lu}
\affiliation{Center for Advanced Quantum Studies, Applied Optics Beijing Area Major Laboratory, and Department of Physics, Beijing Normal University, Beijing, China}

\author{Robert Birgeneau}
\affiliation{Physics Department, University of California, Berkeley, California 94720, USA}
\affiliation{Materials Science Division, Lawrence Berkeley National Lab, Berkeley, California 94720, USA}

\author{Yu Song}
\email{yusong\_phys@zju.edu.cn}
\affiliation{Center for Correlated Matter and School of Physics, Zhejiang University, Hangzhou 310058, China}
\affiliation{Physics Department, University of California, Berkeley, California 94720, USA}
\affiliation{Materials Science Division, Lawrence Berkeley National Lab, Berkeley, California 94720, USA}

\begin{abstract}
Most iron-based superconductors exhibit stripe-type magnetism, characterized by the ordering vector ${\bf Q}=(\frac{1}{2},\frac{1}{2})$. In contrast, Fe$_{1+y}$Te, the parent compound of the Fe$_{1+y}$Te$_{1-x}$Se$_x$ superconductors, exhibits double-stripe magnetic order associated with the ordering vector ${\bf Q}=(\frac{1}{2},0)$. Here, we use elastic neutron scattering to investigate heavily Cu-substituted (Fe$_{1-x}$Cu$_x$)$_{1+y}$Te compounds and reveal that \ys{(1) for $x\gtrsim0.4$, short-range magnetic order emerges around the stripe-type vector at ${\bf Q}=(\frac{1}{2}\pm\delta,\frac{1}{2}\pm\delta,\frac{1}{2})$ with $\delta\approx0.05$; (2) the short-range magnetic order is associated with a superstructure modulation at ${\bf Q}=(\frac{1}{3},\frac{1}{3},\frac{1}{2})$, with the magnetic correlation length shorter than that for the superstructure; and (3) for $x\gtrsim0.55$, we observe an additional inter-grown phase with higher Cu-content, characterized by a superstructure modulation vector ${\bf Q}=(\frac{1}{3},\frac{1}{3},0)$ and magnetic peaks at ${\bf Q}=(\frac{2}{3},\frac{1}{3},\frac{1}{2})/(\frac{1}{3},\frac{2}{3},\frac{1}{2})$. The positions of superstructure peaks suggest that relative to the tetragonal unit cell of Fe$_{1+y}$Te, heavy Cu-substitution leads to Fe-Cu orderings that expand the unit cell by $\sqrt{2}\times3\sqrt{2}$ times in the $ab$-plane, corroborated by first-principles calculations that suggest the formation of spin chains and spin ladders due to Fe-Cu ordering}.
Our findings show that stripe-type magnetism is common in magnetically diluted iron pnictides and chalcogenides, despite the varying associated atomic orderings.
\end{abstract}

\maketitle
\section{Introduction}
\begin{figure}
	\includegraphics[width=1\columnwidth]{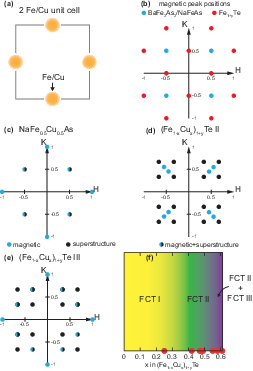} \protect\caption{(a) \ys{In-plane} 2-Fe unit cell of the FeSCs. With Cu-substitution, the Fe site may be occupied by either Fe or Cu. (b) Schematic comparison of magnetic peak positions in BaFe$_2$As$_2$/NaFeAs and Fe$_{1+y}$Te. Schematic diagrams for the positions of magnetic and superstructure peaks in (c) NaFe$_{0.5}$Cu$_{0.5}$As, (d) (Fe$_{1-x}$Cu$_x$)$_{1+y}$Te II, and (e) (Fe$_{1-x}$Cu$_x$)$_{1+y}$Te III. \ys{Main structural Bragg peaks are not shown in (b)-(e).} (f) The schematic phase diagram for (Fe$_{1-x}$Cu$_x$)$_{1+y}$Te (FCT). FCT~I does not exhibit superstructure peaks, FCT~II exhibits \ys{half-integer-$L$ $(\frac{1}{3},\frac{1}{3})$} superstructure peaks, and FCT~III exhibits \ys{integer-$L$ $(\frac{1}{3},\frac{1}{3})$} superstructure peaks. For $x\gtrsim0.55$, FCT II and III are inter-grown. The red circles represent samples studied in this work. The $y$-axis does not correspond to a physical quantity. 
	}
	\label{Fig1}
\end{figure}

Magnetic fluctuations may facilitate unconventional superconductivity \cite{Scalapino_RMP}, thus the character and origin of magnetism are pivotal issues in understanding unconventional superconductors. For most iron-based superconductors (FeSCs), superconductivity appears in the vicinity of stripe-type antiferromagnetic (AFM) order, characterized by the ordering vector ${\bf Q}=(\frac{1}{2},\frac{1}{2})$ in the two-Fe tetragonal unit cell [Figs.~\ref{Fig1}(a) and (b)] \cite{Dai_RMP,Stewart_RMP}. 
In contrast, for the Fe$_{1+y}$Te$_{1-x}$Se$_x$ superconductors \cite{Wen2015,Tranquada_JPCM}, their parent compound Fe$_{1+y}$Te exhibits bicollinear magnetic order with the ordering vector ${\bf Q}=(\frac{1}{2},0)$ [Fig.~\ref{Fig1}(b)] \cite{WBao2009,SLi2009}. The stripe-type magnetism in the FeSCs may arise from the nesting of Fermi surfaces \cite{Singh2008,Mazin2010} or local-moments that exhibit frustrated magnetic interactions \cite{Si2008}, whereas an interplay between  local-moments and itinerant carriers is suggested to be important for understanding the magnetism in Fe$_{1+y}$Te \cite{Yin2010}.   

The magnetism of FeSC parent compounds such as BaFe$_2$As$_2$ and NaFeAs can be effectively tuned via doping on the Fe site. For example, Co- and Ni-substitution leads to electron-doping and results in the suppression of AFM order and the emergence of superconductivity \cite{Canfield2010,Wen2011}. The effect of Cu-substitution is more complex. At low substitution levels, in addition to electron-doping and suppressing AFM order, the Cu atoms also lead to strong impurity potentials \cite{MGKim2012,Ideta2013} and weakened superconductivity \cite{NNi2010,AFWang2013}. With increasing Cu substitution level, the electron-doping contributed per Cu decreases \cite{STCui2013,Ideta2013}, and the Cu dopants eventually become nonmagnetic and no longer contribute to the electronic density of states at the Fermi level \cite{YJYan2013}. 

In heavily Cu-substituted NaFe$_{1-x}$Cu$_x$As, a correlated insulator appears for $x\gtrsim0.2$ \cite{CYe2015,CEMatt2016,Song2016,ACharnukha2017}, accompanied by Fe-Cu ordering into chains and magnetic order at ${\bf Q}=(\frac{1}{2},\frac{1}{2})$ [Fig.~\ref{Fig1}(c)] \cite{Song2016,YXin2020}. In Ba(Fe$_{1-x}$Cu$_x$)$_2$As$_2$, $\omega/T$ scaling is found near a putative AFM quantum critical point at $x=0.043$ \cite{MGKim2015}, and short-range AFM order at the stripe-type vector reemerges for $x\gtrsim0.15$, accompanied by insulating-like electrical transport, without detectable Fe-Cu ordering \cite{WWang2017}. In the case of (Fe$_{1-x}$Cu$_x$)$_{1+y}$Te (FCT), AFM order at the double-stripe vector $(\frac{1}{2},0)$ becomes suppressed for $x\approx0.1$ \cite{JWen2012} while a spin glass state with insulating-like electrical transport appears for larger Cu content (up to $x\approx0.5$) \cite{HWang2012,PValdivia2015}. Whether the spin glass state in FCT is associated with short-range magnetic order (mSRO), and whether heavy Cu-substitution in FCT leads to Fe-Cu ordering as in NaFe$_{1-x}$Cu$_x$As, are yet unclear.

In this work, we examine these issues using elastic neutron diffraction and first-principles calculations. We find that FCT with $x\gtrsim0.4$ exhibits mSRO at ${\bf Q}=(\frac{1}{2}\pm\delta,\frac{1}{2}\pm\delta,L)$, with $\delta\approx0.05$ and half-integer-$L$. The mSRO is associated with a superstructure modulation at half-integer-$L$ $(\frac{1}{3},\frac{1}{3})$ positions [Fig.~\ref{Fig1}(d)]. For $x\gtrsim0.55$, we discover an inter-grown phase with superstructure peaks at integer-$L$ $(\frac{1}{3},\frac{1}{3})$ positions, and magnetic peaks at half-integer-$L$ $(\frac{1}{3},\frac{2}{3})/(\frac{2}{3},\frac{1}{3})$ positions [Fig.~\ref{Fig1}(e)]. Possible structural models consistent with the observed superstructure peaks are studied using first-principles calculations, suggesting candidate phases with Fe-Cu ordering into chains or ladders. These results suggest three phases in the phase diagram of FCT, one without Fe-Cu ordering (FCT~I), one with a superstructure modulated by half-integer-$L$ $(\frac{1}{3},\frac{1}{3})$ (FCT~II), and one with a superstructure modulated by integer-$L$ $(\frac{1}{3},\frac{1}{3})$ (FCT~III) [Fig.~\ref{Fig1}(f)]. Our findings suggest that stripe-type magnetism is common in magnetically-diluted iron pnictides and chalcogenides, despite the varied atomic orderings (or lack thereof) in different systems. Moreover, the tendency towards atomic ordering in these magnetically diluted materials provides a pathway for the study of correlated electrons in quasi-one-dimensional and cluster systems.

\section{Methods}
\subsection{Experimental details}

Single crystals of (Fe$_{1-x}$Cu$_x$)$_{1+y}$Te were synthesized using the modified Bridgeman method \cite{PValdivia2015,Helm2017}. A series of samples were synthesized at Beijing Normal University with the nominal compositions $y_{\rm nom}=0.1$ and $x_{\rm nom}=0.2, 0.3, 0.4, 0.5,$ and 0.6 (Growth A). Samples with the nominal composition $x_{\rm nom}=0.5$ and $y_{\rm nom}=0.1$ were synthesized at the Lawrence Berkeley National Laboratory (Growth B). Two samples from Refs.~\cite{PValdivia2015,Helm2017} (Growth C) were also studied in this work.
The electrical resistivity $\rho(T)$ of samples from Growth~A were measured using the standard four-probe method.

The samples' compositions were determined using energy-dispersive spectroscopy (EDS), by assuming a full occupancy of the Te site. The resulting values of $x$ and $y$, as determined from EDS, are summarized in Table.~\ref{Tab1}, together with a summary of superstructure and magnetic peaks. Multiple points on each sample were probed, and the standard deviation between different points are used to estimate the uncertainties of $x$ and $y$. Compared to samples from Growth B and C, those from Growth~A have a higher occupation of the interstitial site (larger values of $y$). In this work, we reference the values of $x$ and $y$ determined from EDS measurements.

\begin{table*}[ht]
	\begin{tabular}{|c|c|c|c|c|c|c|c|c|}
		\hline
		~~Growth~~ & ~~~~$x_{\rm nom}$~~~~ & ~~~~$y_{\rm nom}$~~~~ & ~~~~~$x$~~~~~ & ~~~~~$y$~~~~~ & \makecell{~$(\frac{1}{3},\frac{1}{3},\frac{1}{2})$-type \\ superstructure~} & \makecell{~$(\frac{1}{3},\frac{1}{3},0)$-type \\ superstructure~}  & \makecell{~$(\frac{1}{2}\pm\delta,\frac{1}{2}\pm\delta,\frac{1}{2})$-type \\ mSRO~} & \makecell{~$(\frac{1}{3},\frac{2}{3},\frac{1}{2})$-type \\ magnetic order~} \\ \hline\hline
		A & 0.2           & 0.1           & 0.25(2)    & 0.20(3)   & $\times$ & $\times$  & $\times$ & ---  \\ \hline
		A & 0.3           & 0.1           & 0.42(1)    & 0.24(4)   & \checkmark & $\times$  & \checkmark & ---  \\ \hline
		A & 0.4           & 0.1           & 0.48(3)    & 0.30(5)   & \checkmark & $\times$  & \checkmark & ---  \\ \hline
		A & 0.5           & 0.1           & 0.58(2)    & 0.37(3)   & \checkmark & \checkmark  & \checkmark & ---  \\ \hline
		A & 0.6           & 0.1           & 0.61(1)    & 0.32(3)   & \checkmark & \checkmark  & \checkmark & --- \\ \hline
		B & 0.5           & 0.1           & 0.55(1) & 0.20(3)      & \checkmark & \checkmark  & \checkmark & \checkmark  \\ \hline
		C & 0.46          & 0.08          & 0.49(5) & 0.22(3)      & \checkmark & ---  & \checkmark & ---  \\ \hline
		C & 0.42          & 0.18          & 0.47(3) & 0.22(3)      & \checkmark & ---  & \checkmark & ---  \\ \hline
	\end{tabular}
	\caption{\label{Tab1} The nominal and measured sample compositions for FCT samples studied in this work. The compositions for samples from Growth~C are from Ref.~\cite{PValdivia2015}. The superstructure and magnetic peaks are also summarized for comparison, with the symbols {\checkmark} and $\times$ respectively corresponding to their presence and absence. The --- symbol corresponds to peaks that were not examined in this study.}
	
\end{table*}


Elastic neutron scattering measurements on samples from Growth A were carried out using the Fixed-Incident Energy Triple-Axis Spectrometer (HB-1A) at the High-Flux Isotope Reactor (HFIR), Oak Ridge National Laboratory (ORNL). Consistent experimental setups are used in these measurements, and the measured intensities are reported in arbitrary units after normalization by the sample mass. Samples from Growth B were studied on the Elastic Diffuse Scattering Spectrometer (CORELLI) and the Single-Crystal Diffractometer (TOPAZ) at the Spallation Neutron Source (SNS), ORNL. The CORELLI and TOPAZ data were transformed into the 3D reciprocal space via the standard reduction algorithm available at the beamlines. Samples from Growth C were studied using the Double-Focusing Triple-Axis Spectrometer (BT-7) at the NIST Center for Neutron Research (NCNR) and HB-1A at the HFIR. The measured intensities of samples from Growths~B and C are reported in arbitrary units.        

\subsection{First-principles calculations}
To study the possible superstructures of FCT, we performed first-principles density functional theory (DFT) simulations as implemented in the \texttt{VASP} package \cite{Kresse1993,Kresse1999}. The ion-electron interactions were approximated with the projected augmented wave (PAW) method \cite{Kresse1999,Blochl1994}, and the Perdew, Burke and Enzerhoff (PBE) flavor of generalized gradient approximation to the exchange-correlation functional were chosen \cite{Perdew1996}. The energy cutoff of plane-wave basis was set to 590~eV, and $\Gamma$ centered $k$-meshes with spacing less than 0.02~{\AA}$^{-1}$ were used to perform the integration of the Brillouin zone. All lattice constants and internal atomic coordinates were fully relaxed until forces on each atom is smaller than 0.001~eV/{\AA}. Since we are interested in the formation of superstructures during sample crystallization, which takes place at temperatures much higher than $T_{\rm N}$, magnetism and spin-orbit coupling were not considered in our calculations.

\section{Results}
\subsection{Electrical transport of FCT}
\begin{figure}
	\includegraphics[width=1\columnwidth]{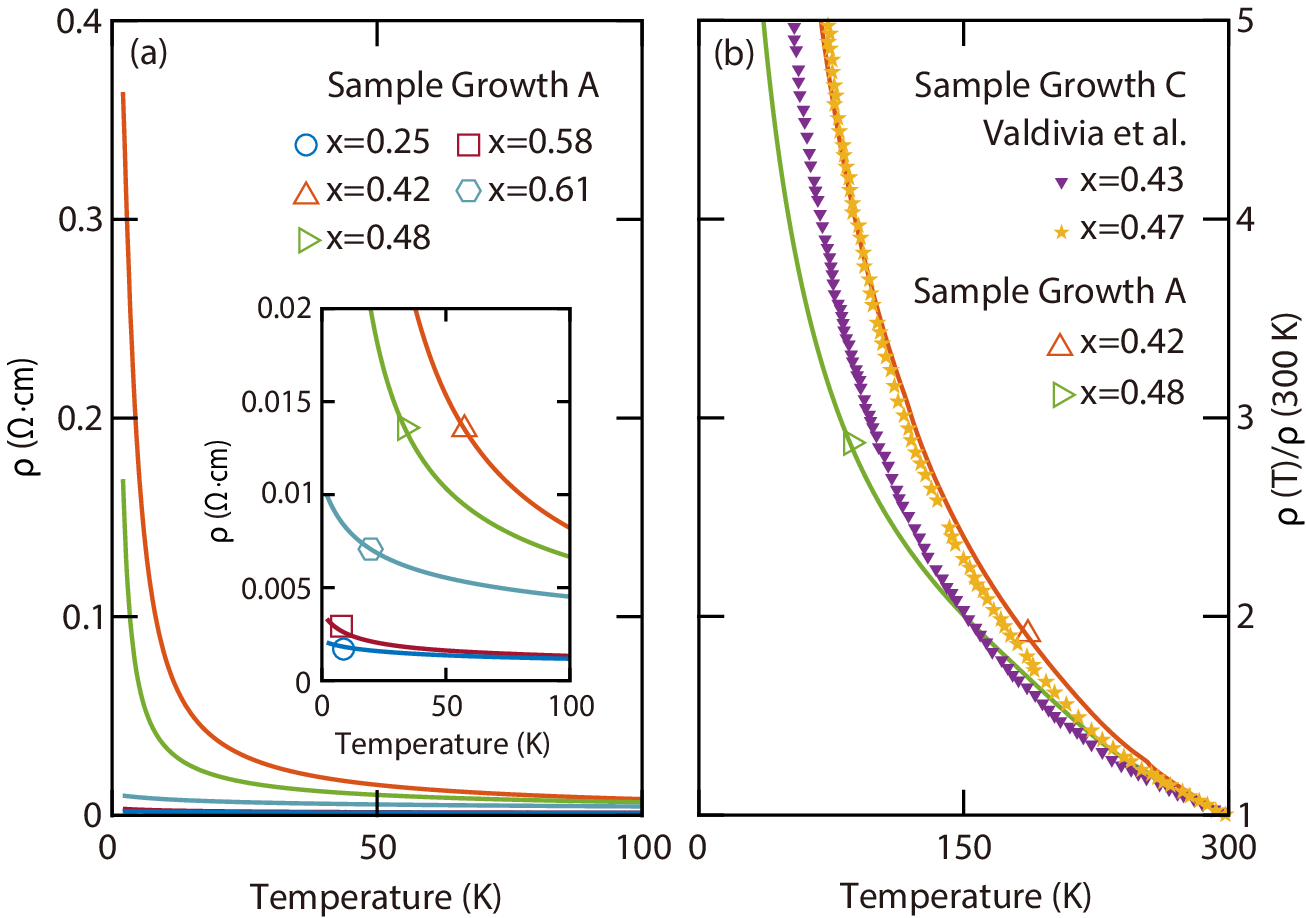} \protect\caption{
		(a) In-plane electrical resistivity $\rho(T)$ for FCT samples. The inset zooms in around low temperatures. (b) Comparison of $\rho(T)/\rho(\rm{300~K})$ for FCT samples from Growths~A and C \cite{PValdivia2015}. 	
	}
	\label{rho}	
\end{figure}

Electrical resistivity for FCT samples with $x\gtrsim0.25$  (Growth~A) are shown in Fig.~\ref{rho}(a), with semiconducting behaviors observed in all cases. FCT becomes more insulating as $x$ increases from 0.25 to 0.42 and 0.48, but then becomes less insulating as $x$ is further increased to 0.58 and 0.61. The evolution of electrical transport in Fig.~\ref{rho}(a) is broadly consistent with results in Ref.~\cite{PValdivia2015}, which finds that FCT becomes more insulating with increasing Cu-content up to $x\approx0.47$. This broad consistency is also seen in the similar behaviors of $\rho(T)/\rho(\rm{300~K})$ for FCT samples (with $x$ between 0.42 and 0.48) from Growths~A and C [Fig.~\ref{rho}(b)].  

\subsection{mSRO in FCT}
\begin{figure}
	\includegraphics[width=1\columnwidth]{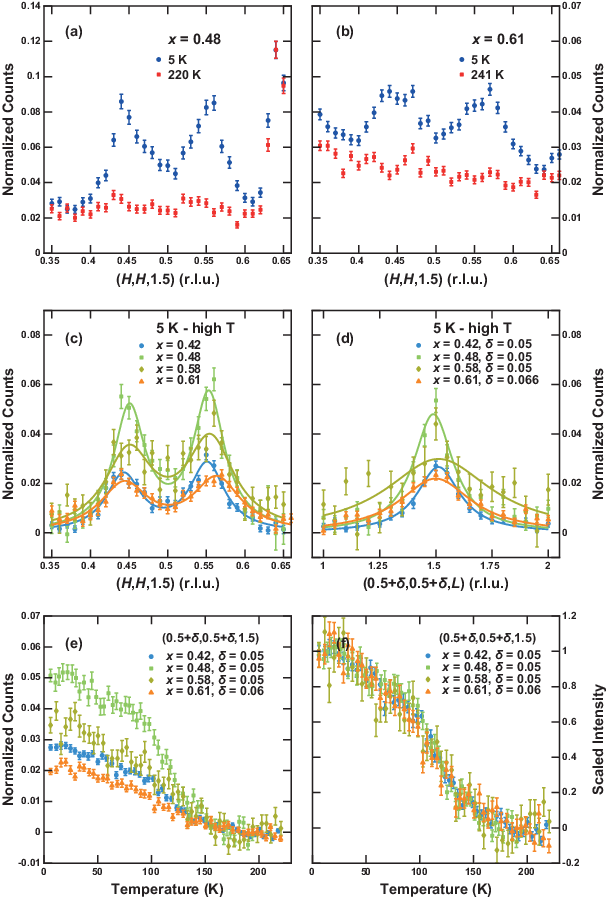} \protect\caption{
	Scans along $(H,H,\frac{3}{2})$ for FCT with (a) $x=0.48$ and (b) $x=0.61$ at 5~K and $T>200$~K. (c) $(H,H,\frac{3}{2})$ and (d) $(\frac{1}{2}+\delta,\frac{1}{2}+\delta,L)$ scans for FCT, subtracted by the corresponding high temperature data ($T=220$~K for $x=0.42$ and 0.48, $T=241$~K for $x=0.58$ and 0.61). (e) Temperature dependence of the elastic intensity at $(\frac{1}{2}+\delta,\frac{1}{2}+\delta,\frac{3}{2})$ for FCT, the average of data at $T\geq170$~K have been subtracted as background. (f) The data in panel (e) are scaled together by further dividing the average of data with $T\leq30$~K. \ys{Data in this figure were measured for FCT samples (Growth~A) using HB-1A.} 	
	}
	\label{Fig_mag}
\end{figure}

Figs.~\ref{Fig_mag}(a) and (b) show elastic scans along $(H,H,\frac{3}{2})$ for FCT samples with $x=0.48$ and $0.61$ (Growth A), at both 5~K and $T>200$~K. As can be seen, a pair of broad peaks centered around $(\frac{1}{2},\frac{1}{2},\frac{3}{2})$ are present at 5~K, which \ys{mostly} vanish when $T>200$~K. The 5~K data, \ys{with the corresponding $T>200$~K data subtracted}, are shown in Fig.~\ref{Fig_mag}(c) for $x=0.42$, 0.48, 0.58 and 0.61, and reveal the presence of similar mSRO in all these samples. A $x=0.25$ sample was also studied, but no detectable magnetic peaks were found. Given Cu becomes nonmagnetic in heavily Cu-substituted Sr(Fe$_{1-x}$Cu$_x$)$_2$As$_2$ \cite{YJYan2013} and NaFe$_{1-x}$Cu$_x$As \cite{Song2016}, we assume that Cu is nonmagnetic in FCT samples with $x\gtrsim0.4$, and collective magnetism such as the mSRO arise from Fe.  
 
The data in Fig.~\ref{Fig_mag}(c) are well described by two Lorentzian peaks centered around $(\frac{1}{2},\frac{1}{2},\frac{3}{2})$:
\begin{equation}\label{twoLorentz}
I({\bf Q})=\frac{A_1}{[H-(\frac{1}{2}-\delta_1)]^2+\kappa^2}+\frac{A_2}{[H-(\frac{1}{2}+\delta_2)]^2+\kappa^2},
\end{equation} 
where $A_i$ are the intensity scale factors for the two peaks, $\delta_i$ are the shifts from $(\frac{1}{2},\frac{1}{2})$ along the in-plane longitudinal direction, and $\kappa$ is the half-width-at-half-maximum (HWHM) of the Lorentzian peaks. $\kappa$ is related to the correlation length through $\xi_{110}=a/(\sqrt{2}\pi\kappa)$, where the factor of $\sqrt{2}$ rather than 2 is due to the scan being along the $(110)$ direction. The fit values $\delta_1$ and $\delta_2$ are similar, with an average value $\delta=(\delta_1+\delta_2)/2\approx0.05$. 
Scans along $L$ centered on the right peak in Fig.~\ref{Fig_mag}(c) are presented in Fig.~\ref{Fig_mag}(d), revealing a single peak centered at $L=\frac{3}{2}$ for each sample. These $L$-scans are well-described by a single Lorentzian peak, and the correlation length can be extracted via $\xi_{c}=c/(2\pi\kappa)$. We note instrumental resolution was not considered in our analysis, so the fit $\kappa$ are upper limits, and the corresponding correlation lengths are lower limits. 

The temperature dependence of the magnetic intensity at $(\frac{1}{2}+\delta,\frac{1}{2}+\delta,\frac{3}{2})$ are shown in Fig.~\ref{Fig_mag}(e), revealing a gradual \ys{increase} of magnetic intensity below $T\approx170$~K. Fig.~\ref{Fig_mag}(f) shows that the scaled temperature dependence overlap for different samples. This contrasts with behaviors found in NaFe$_{1-x}$Cu$_x$As, where the temperature dependence of the magnetic intensity varies significantly with Cu substitution level \cite{Song2016}.    

\begin{figure}
	\includegraphics[width=1\columnwidth]{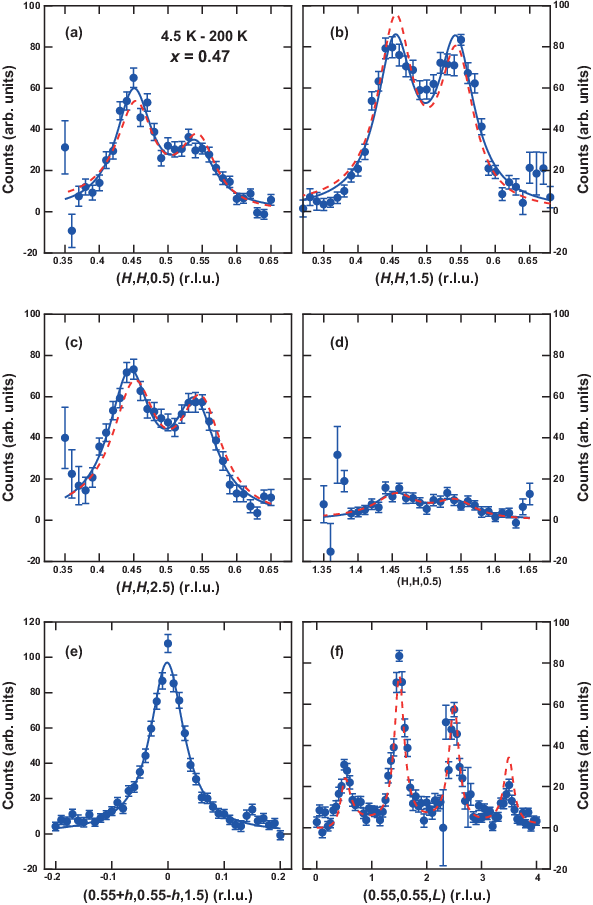} \protect\caption{
		Scans for a $x=0.47$ FCT sample along $(110)$ centered at (a) $(\frac{1}{2},\frac{1}{2},\frac{1}{2})$, (b) $(\frac{1}{2},\frac{1}{2},\frac{3}{2})$, (c) $(\frac{1}{2},\frac{1}{2},\frac{5}{2})$, and (d) $(\frac{3}{2},\frac{3}{2},\frac{1}{2})$. (e) Scan along $(1\bar{1}0)$ centered at $(0.55,0.55,\frac{3}{2})$ for the $x=0.47$ FCT sample. (f) $(0.55,0.55,L)$ scan for the $x=0.47$ FCT sample over a large $L$-range. All scans are measured at 4.5~K, and the corresponding 200~K scan have been subtracted as background. The solid lines are fits to Eq.~\ref{twoLorentz} or a single Lorentzian peak, the dashed line in (f) is a fit to Eq.~\ref{LatticeSumL}, and the dashed lines in (a)-(d) are fits to Eq.~\ref{LatticeSumHH}. \ys{Data in this figure were measured for FCT samples (Growth~C) using HB-1A.}	
	}
	\label{Fig_mag2}
\end{figure}

The mSRO is also studied for a $x=0.47$ FCT sample from Growth C, with the 4.5~K data in multiple Brillouin zones shown in Figs.~\ref{Fig_mag2}(a)-(d), after subtracting the 200~K data. In all cases, a pair of diffuse peaks are observed at positions equivalent to $(\frac{1}{2}\pm\delta,\frac{1}{2}\pm\delta,\frac{1}{2})$. In Figs.~\ref{Fig_mag2}(a) and (c), the intensities of the two peaks are highly asymmetric, and is not captured by the magnetic form factor alone. It is interesting that the maximum intensity occurs at $L=\frac{3}{2}$ rather than $L=\frac{1}{2}$, further confirmed in the scan along $(0.55,0.55,L)$ [Fig.~\ref{Fig_mag2}(f)]. We find that the momentum dependence of magnetic intensity in Fig.~\ref{Fig_mag2}(f) is reasonably described by a lattice sum of Lorentzian functions polarized along the in-plane longitudinal $(110)$ direction (red dashed line):
\begin{equation}\label{LatticeSumL}
I({\bf Q})=f(Q)^2 (1-Q_{110}^2/Q^2)\sum_{i=-\infty}^{\infty}\frac{A}{(L-(i+\frac{1}{2}))^2+\kappa^2},
\end{equation}
where $A$ is an intensity scale factor, $f(Q)$ is the Fe$^{2+}$ magnetic form factor, $Q_{110}$ is the component of the momentum transfer along the $(110)$ direction, $(1-Q_{110}^2/Q^2)$ is the polarization factor, and $\kappa$ is the HWHM of the Lorentzian peaks. The scans along $(110)$ in Figs.~\ref{Fig_mag2}(a)-(d) are also reasonably described by a similar model (red dashed lines):
\begin{equation} \label{LatticeSumHH}
\begin{split}
&I({\bf Q})=f(Q)^2 (1-Q_{110}^2/Q^2)\times\\
&\sum_{i=-\infty}^{\infty}\frac{A}{(H-(i+\frac{1}{2}-\delta))^2+\kappa^2}+\frac{A}{(H-(i+\frac{1}{2}+\delta))^2+\kappa^2}.
\end{split}
\end{equation}

The observation that the elastic magnetic signal in FCT can be reasonably modeled by Eqs.~\ref{LatticeSumL} and \ref{LatticeSumHH} suggest that the spins are dominantly polarized along the in-plane longitudinal direction, similar to the stripe-type magnetic order in the FeSCs \cite{Dai_RMP}. 

Figs.~\ref{Fig_mag2}(a)-(d) unequivocally demonstrate that the mSRO in FCT is split along the in-plane longitudinal direction, forming two peaks at $(\frac{1}{2}\pm\delta,\frac{1}{2}\pm\delta)$ with $\delta\approx0.05$. To examine whether a similar splitting of magnetic peaks occurs along the in-plane transverse direction, we mounted the $x=0.47$ sample in the $(113)\times(1\bar{1}0)$ scattering plane, which in combination with a small tilt of the sample table allows the $(0.55+h,0.55-h,1.5)$ scan to be carried out. As can be seen in Fig.~\ref{Fig_mag2}(e), in contrast to the in-plane longitudinal direction, a single peak is observed along the in-plane transverse direction. 

Based on data in Figs.~\ref{Fig_mag} and \ref{Fig_mag2}, we find that the mSRO peaks in FCT are split by $\delta\approx0.05$ along the in-plane longitudinal direction, but are centered at half-integer positions along the in-plane transverse direction and along $L$, as schematically depicted in Fig.~\ref{Fig1}(d). We note mSROs with peaks transversely split around $(\frac{1}{2},\frac{1}{2})$ are observed in Co- and Ni-doped BaFe$_2$As$_2$ \cite{Pratt2011,Luo2012}. 

\begin{figure}
	\includegraphics[width=1\columnwidth]{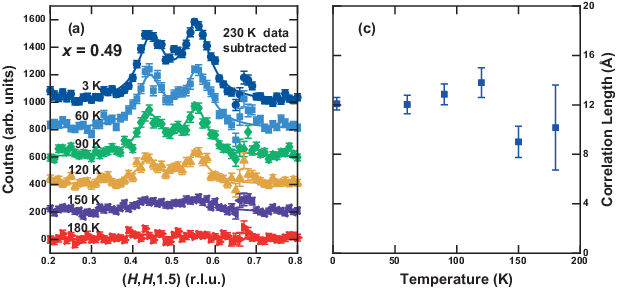} \protect\caption{
	(a) Scans along $(110)$ centered at $(\frac{1}{2},\frac{1}{2},\frac{3}{2})$ for a $x=0.49$ sample at various temperatures, with the 230~K data subtracted as background. The data have been shifted vertically for clarity. (b) The temperature evolution of the correlation length, obtained by fitting the data in panel (a) to Eq.~\ref{twoLorentz}. \ys{Data in this figure were measured for FCT samples (Growth~C) using BT-7.}
	}
	\label{Fig_Tdep}
\end{figure}

Scans along $(H,H,\frac{3}{2})$ at various temperatures are carried out for a $x=0.49$ sample (Growth C), with results shown in Fig.~\ref{Fig_Tdep}(a). As can be seen, the peak shape hardly changes with temperature. By fitting the data in Fig.~\ref{Fig_Tdep}(a) to Eq.~\ref{twoLorentz}, we find an essentially temperature-independent correlation length of $\approx10$~{\AA} [Fig.~\ref{Fig_Tdep}(b)].   

\subsection{Superstructure in FCT}

\begin{figure}
	\includegraphics[width=1\columnwidth]{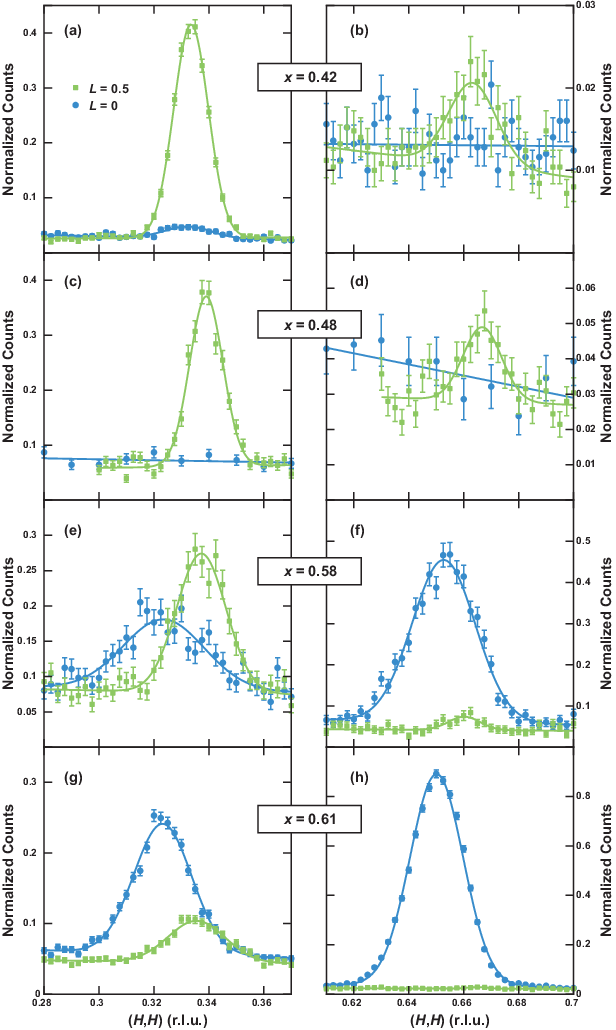} \protect\caption{Scans at 5~K along $(110)$ around ${\bf Q}=(\frac{1}{3},\frac{1}{3},L)$, for FCT samples with (a) $x=0.42$, (c) $x=0.48$, (e) $x=0.58$, and (g) $x=0.61$. Similar scans around ${\bf Q}=(\frac{2}{3},\frac{2}{3},L)$ are shown in panels (b), (d), (f) and (g). The solids lines are fits to Gaussian peaks on linear backgrounds. \ys{Data in this figure were measured for FCT samples (Growth~A) using HB-1A.}
	}
	\label{FigSS_H}
\end{figure}

\begin{figure}
	\includegraphics[width=0.85\columnwidth]{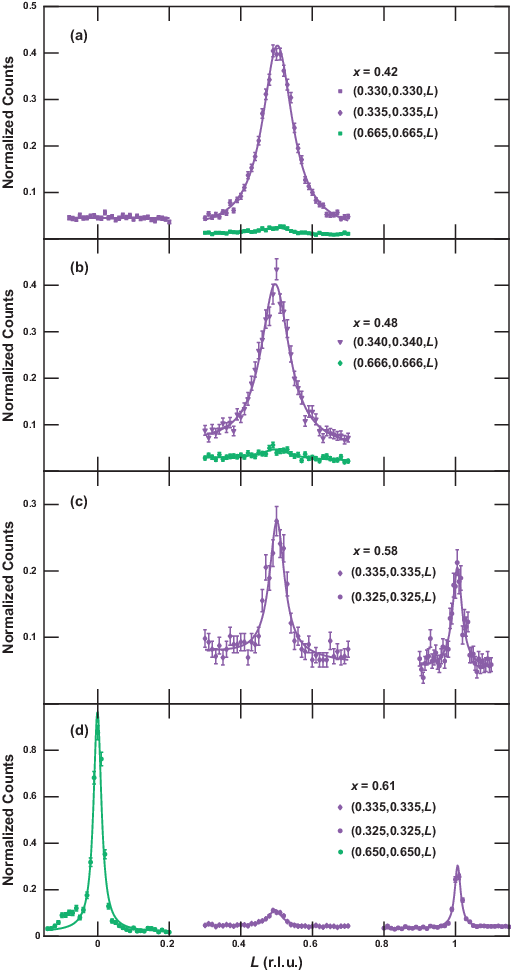} \protect\caption{$L$-scans of superstructure peaks at 5~K in FCT samples with (a) $x=0.42$, (b) $x=0.48$, (c) $x=0.58$, and (d) $x=0.61$. The solids lines are fits to Lorentzian peaks on linear backgrounds. \ys{Data in this figure were measured for FCT samples (Growth~A) using HB-1A.}
	}
	\label{FigSS_L}
\end{figure}

Motivated by the observation of superstructure peaks at half-integer-$L$ $(\frac{1}{2},\frac{1}{2})$ positions in NaFe$_{1-x}$Cu$_x$As [Fig.~\ref{Fig1}(c)], we searched for superstructure peaks in FCT along high symmetry directions, with findings summarized in Figs.~\ref{FigSS_H} and \ref{FigSS_L}. In Fig.~\ref{FigSS_H}, scans along $(110)$ centered around $(\frac{1}{3},\frac{1}{3},L)$ and $(\frac{2}{3},\frac{2}{3},L)$, with $L=0$ and $\frac{1}{2}$, are shown for FCT samples with $x=0.42$, 0.48, 0.58, and 0.61 (Growth A). For $x=0.42$ and 0.48, clear superstructure peaks are observed at $(\frac{1}{3},\frac{1}{3},\frac{1}{2})$ and $(\frac{2}{3},\frac{2}{3},\frac{1}{2})$ positions, whereas little or no intensity is seen at $L=0$ positions [Figs.~\ref{FigSS_H}(a)-(d)]. While a small peak is seen at $(\frac{1}{3},\frac{1}{3},0)$ in the $x=0.42$ sample, \ys{the absence of a peak along $L$ [Fig.~\ref{FigSS_L}(a)] suggests that it may be due to a scattering rod}. Therefore, we conclude that in the $x=0.42$ and 0.48 samples, the superstructure peaks are observed at half-integer-$L$ $(\frac{1}{3},\frac{1}{3})$ and $(\frac{2}{3},\frac{2}{3})$ positions. 

For the $x=0.58$ and 0.61 samples, in addition to the half-integer-$L$ superstructure peaks, integer-$L$ superstructure peaks are also observed, although with in-plane momenta slightly smaller than $(\frac{1}{3},\frac{1}{3})$ and $(\frac{2}{3},\frac{2}{3})$ [Figs.~\ref{FigSS_H}(e)-(h)]. We rule out this being an incommensurate structural modulation, since in such a case the peaks should be at  $(\frac{1}{3}-\epsilon,\frac{1}{3}-\epsilon)$ and $(\frac{2}{3}+\epsilon,\frac{2}{3}+\epsilon)$, inconsistent with the experimental observation. As will be discussed below, these are in fact integer-$L$ $(\frac{1}{3},\frac{1}{3})$ and $(\frac{2}{3},\frac{2}{3})$ superstructure peaks associated with an inter-grown phase. With the increase in $x$, these integer-$L$ $(\frac{1}{3},\frac{1}{3})$ superstructure peak gains intensity, suggesting an increase in the volume fraction of the inter-grown phase.  

Our observation of superstructure peaks is corroborated by $L$-scans shown in Fig.~\ref{FigSS_L}. In the $x=0.42$ sample, clear peaks are observed at $(\frac{1}{3},\frac{1}{3},\frac{1}{2})$ and $(\frac{2}{3},\frac{2}{3},\frac{1}{2})$, although the latter is much weaker [Fig.~\ref{FigSS_L}(a)]. These peaks are also observed in the $x=0.48$ sample [Fig.~\ref{FigSS_L}(b)]. 
In the $x=0.58$ and 0.61 samples, superstructure peaks are observed in $L$-scans at both integer-$L$ and half-integer-$L$ positions [Figs.~\ref{FigSS_L}(c) and (d)], consistent with observations in Fig.~\ref{FigSS_H}.

\begin{figure}
	\includegraphics[width=1\columnwidth]{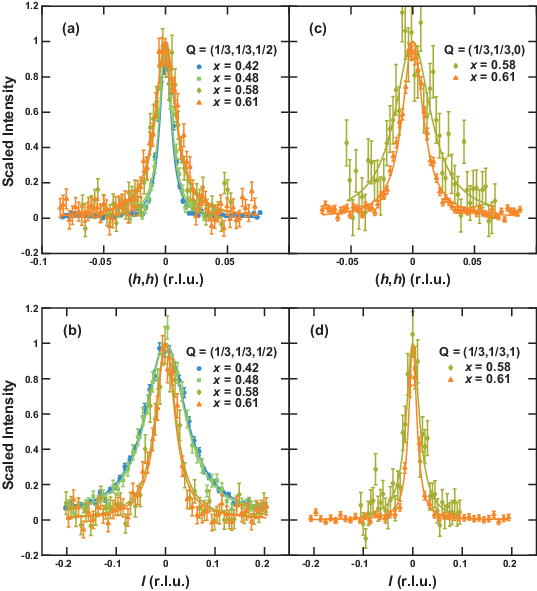} \protect\caption{A comparison of the superstructure peak widths at 5~K in FCT samples, for scans along (a) $(110)$ and (b) $L$ for the half-integer-$L$ superstructure peaks, and scans along (c) $(110)$ and (d) $L$ for the integer-$L$ superstructure peaks. All peaks are fit to a single Lorentzian peak on a linear background, shown as the solid lines. In these plots, the $x$-axis is subtracted by the fit peak center, the $y$-axis is subtracted by the fit background, and the maximum intensity is scaled to unity. \ys{Data in this figure were measured for FCT samples (Growth~A) using HB-1A.}
	}
	\label{compare_CL}
\end{figure}

The superstructure peaks in Figs.~\ref{FigSS_H} and \ref{FigSS_L} are scaled to unit height and overplotted in Fig.~\ref{compare_CL}, centered at the fit peak positions. As can be seen, upon increasing $x$ from 0.48 to 0.58, the half-integer-$L$ $(\frac{1}{3},\frac{1}{3})$ peak broadens along the $(110)$ direction, while a sharpening along $L$ is observed [Figs.~\ref{compare_CL}(a) and (b)]. In comparison, the peak widths along the two directions changes very little when $x$ is increased from 0.42 to 0.48, and from 0.58 to 0.61. For the integer-$L$ $(\frac{1}{3},\frac{1}{3})$ peak, which is only observed in the $x=0.58$ and 0.61 samples, the peak is found to sharpen along both $(110)$ and $L$ directions with the increase of $x$ [Figs.~\ref{compare_CL}(c) and (d)].   
  
\begin{figure}
	\includegraphics[width=1\columnwidth]{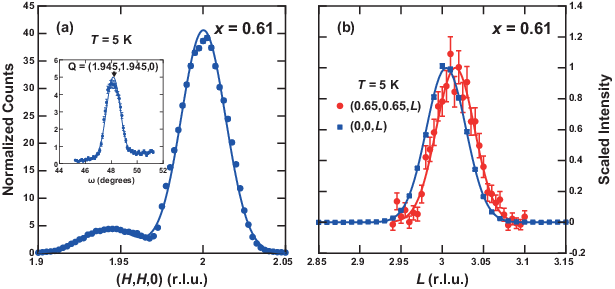} \protect\caption{(a) Longitudinal scan around the $(2,2,0)$ peak for a $x=0.61$ FCT sample at 5~K. The solid line is a fit to the sum of two Gaussian peaks on a linear background. The inset shows a rocking scan centered at $(1.945,1.945,0)$, and the solid line is a fit to a Gaussian peak on a linear background. (b) Comparison of $L$-scans at $(0,0,3)$ and $(0.65,0.65,3)$ for the $x=0.61$ FCT sample. The solid lines are fits to Gaussian peaks on linear backgrounds, the fit backgrounds are subtracted and the maximum intensities are scaled to unity. \ys{Data in this figure were measured for FCT samples (Growth~A) using HB-1A.}  
	}
	\label{phase_separation}
\end{figure}

The appearance of integer-$L$ peaks near $(\frac{1}{3},\frac{1}{3})$ and $(\frac{2}{3},\frac{2}{3})$ in the $x=0.58$ and 0.61 samples, and the fact these peaks are positioned at slightly smaller in-plane momenta compared to the half-integer-$L$ superstructure peaks, suggest that they may be associated with an inter-grown phase (FCT~III) that emerges with increasing $x$. To investigate this possibility, a scan along $(110)$ centered at $(2,2,0)$ is presented in Fig.~\ref{phase_separation}(a) for the $x=0.61$ sample, revealing a smaller side peak centered around $(1.94,1.94,0)$. A rocking scan centered at $(1.945,1.945,0)$ [inset of Fig.~\ref{phase_separation}(a)] excludes this peak being associated with aluminum sample holders or a misaligned grain, and instead evidences an inter-grown phase (FCT~III) with similar lattice parameters and the same orientation as the main phase (FCT~II). Since the $(2,2,0)$ peak for the inter-grown phase appears at a smaller in-plane momentum compared to the main phase, it has a larger in-plane $d$-spacing (by $\sim3\%$). When the integer-$L$ superstructure peaks in Fig.~\ref{FigSS_H} are indexed using the larger in-plane lattice parameter of the inter-grown phase, they are identified as $(\frac{1}{3},\frac{1}{3})$ and $(\frac{2}{3},\frac{2}{3})$ peaks. 

To examine whether the inter-grown phase (FCT~III) also exhibits a different $c$-axis lattice parameter compared to the main phase (FCT~II), a longitudinal scan centered at $(0,0,3)$ is carried out in the $x=0.61$ sample [blue square symbols in Fig.~\ref{phase_separation}(b)], revealing an absence of detectable side peaks. On the other hand, a $L$-scan centered on an integer-$L$ superstructure peak associated with FCT~III [red circle symbols in Fig.~\ref{phase_separation}(b)] reveals that it is centered at a slightly larger $L$-value, compared to the $(0,0,3)$ peak. Assuming that the $(0,0,3)$ peak is dominated by the main phase (FCT~II), we estimate that the out-of-plane $d$-spacing for FCT~III is $\sim0.4\%$ smaller than that of FCT~II. A larger in-plane $d$-spacing and a smaller out-of-plane $d$-spacing suggest that FCT~III has a larger Cu-content compared to FCT~II, based on the evolution of lattice parameters with Cu-content in NaFe$_{1-x}$Cu$_x$As \cite{Song2016} and Sr(Fe$_{1-x}$Cu$_x$)$_2$As$_2$ \cite{YJYan2013}.  

These results suggest the presence of three different phases in FCT, one that does not exhibit any superstructures (FCT~I), one with the half-integer-$L$ $(\frac{1}{3},\frac{1}{3})$ superstructure (FCT~II), and one with the integer-$L$ $(\frac{1}{3},\frac{1}{3})$ superstructure (FCT~III). FCT~I persists up to at least $x=0.25$ without detectable superstructure peaks, FCT~II appears for $x\gtrsim0.4$, and FCT~III is inter-grown with FCT~II for $x\gtrsim0.55$. These findings are summarized in Table.~\ref{Tab1} and are shown schematically in Fig.~\ref{Fig1}(f). Comparing Fig.~\ref{Fig1}(f) with the evolution of $\rho(T)$ in Fig.~\ref{rho} suggests while all FCT phases with $x\gtrsim0.25$ are semiconducting, FCT~II is more insulating than FCT~I and FCT~III.

\begin{figure*}
	\includegraphics[width=1\textwidth]{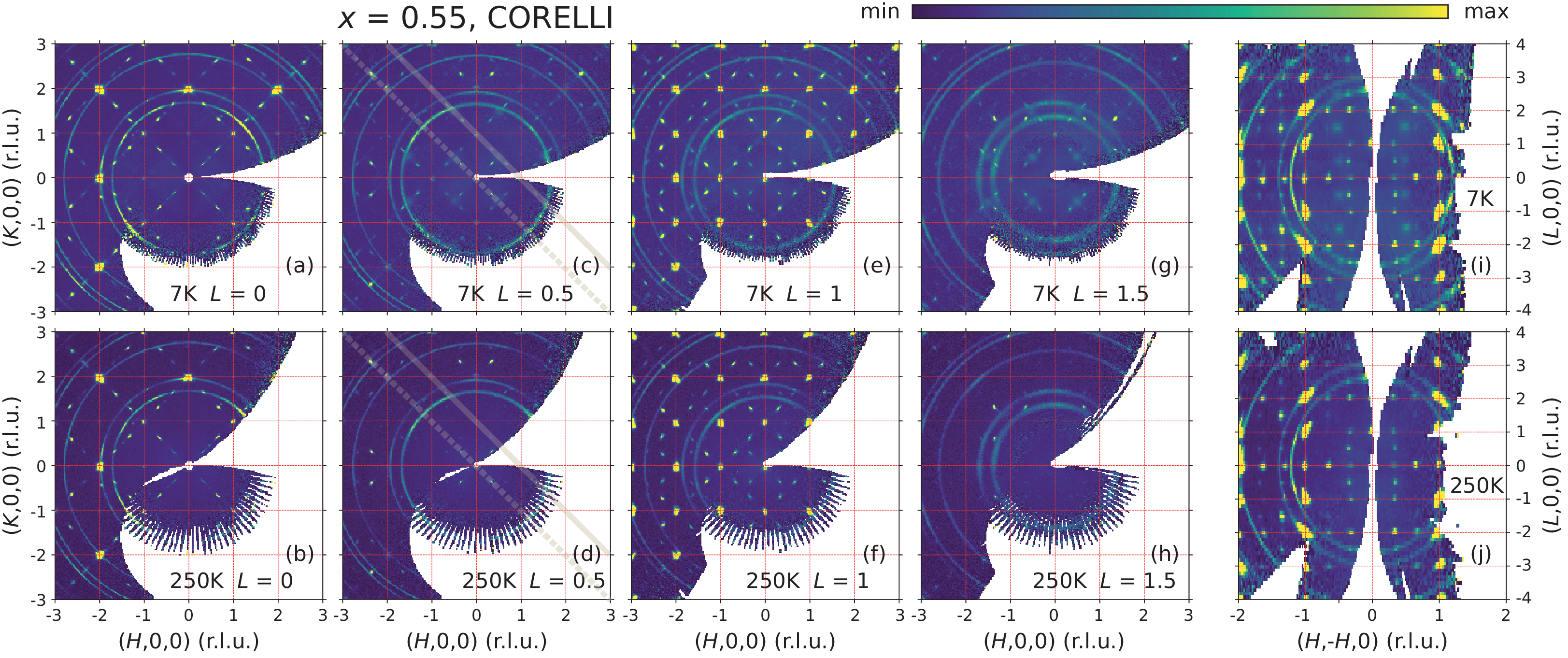} \protect\caption{Diffraction data of a $x=0.55$ FCT sample, with the 7~K $(H,K)$-maps at $L=0$, $\frac{1}{2}$, 1, and $\frac{3}{2}$ respectively shown in panels (a), (c), (e), and (g). The corresponding $(H,K)$-maps at 250~K are respectively shown in panels (b), (d), (f) and (h). (i) and (j) show the $(H,-H,L)$-maps at 7~K and 250K, respectively. Panels (a)-(h) are obtained by binning data $L\pm0.1$ within the central $L$-value, and panels (i) and (j) are obtained by binning $(H,H)$ within $\pm(0.025,0.025)$. Peaks that fall on the dashed gray bands in (c) and (d) do not change significantly with temperature, whereas those on the solid gray bands do. \ys{Data in this figure were measured for FCT samples (Growth~B) using CORELLI.}
	}
	\label{CORELLI}
\end{figure*}

\subsection{Reciprocal space maps for a $x=0.55$ FCT sample}
 
To further probe the mSRO and superstructure peaks in FCT, a $x=0.55$ sample (Growth B) was studied using CORELLI, \ys{which allows the entire reciprocal space to be mapped}. Comparing the integer-$L$ $(H,K)$-maps at 7~K and 250~K [Figs.~\ref{CORELLI}(a), (b), (e), (f)], it can be seen that the integer-$L$ $(\frac{1}{3},\frac{1}{3})$ peaks (associated with FCT~III) are present across multiple Brillouin zones, do not change significantly in intensity upon warming, and do not weaken at large momentum transfers. These observations confirm that they are superstructure (rather than magnetic) peaks. 

Furthermore, the integer-$L$ $(H,K)$-maps clearly reveal that the $(\frac{1}{3},\frac{1}{3})$ and $(\frac{1}{3},-\frac{1}{3})$ peaks have distinct shapes, with the $(\frac{1}{3},\frac{1}{3})$ peaks more elongated along the $(110)$ direction, and the $(\frac{1}{3},-\frac{1}{3})$ peaks more elongated along the $(1\bar{1}0)$ direction. This difference in peak shape, which is consistently observed across multiple Brillouin zones, suggest that the superstructure modulation does not exhibit fourfold rotational symmetry. Instead, the apparent four-fold rotational symmetry of the diffraction data results from the twinning of superstructures that exhibit two-fold rotational symmetry, similar to the twinning of AFM/orthorhombic domains in the FeSCs \cite{Dai_RMP}.

The CORELLI data further reveal the half-integer-$L$ $(\frac{1}{3},\frac{1}{3})$ and $(\frac{1}{3},-\frac{1}{3})$ peaks (associated with FCT~II) also have anisotropic peak shapes [Figs.~\ref{CORELLI}(c), (d), (g), (h)], exactly like the integer-$L$ superstructure peaks associated with FCT~III. The common anisotropy in superstructure peak shapes for FCT~II and FCT~III indicates that both superstructures form \ys{domains that are anisotropic in size}. 

Our results reveal remarkable similarities for FCT~II and FCT~III, both phases exhibit (i) superstructure modulations with the same in-plane ordering vector ${\bf Q}=(\frac{1}{3},\frac{1}{3})$, (ii) two-fold rotational symmetry, and (iii) domain lengths that are shorter along the ordering vector. For example, the observation that $(\frac{1}{3},\frac{1}{3})$ peaks are broader along $(110)$ than along $(1\bar{1}0)$ suggests the typical size of the corresponding domain is shorter along $(110)$ compared to along $(1\bar{1}0)$, and may result from the more complex modulation along the ordering vector, which makes it more difficult to order well along this direction.

The half-integer-$L$ $(H,K)$-maps [Figs.~\ref{CORELLI}(c), (d), (g), (h)] also reproduce the temperature-dependent mSRO around $(\frac{1}{2},\frac{1}{2})$ positions in Figs.~\ref{Fig_mag} and \ref{Fig_mag2}, although the splitting of peaks into pairs at $(\frac{1}{2}\pm\delta,\frac{1}{2}\pm\delta)$ is not observed. The CORELLI data further clearly show that these diffuse scattering are not detectable in higher Brillouin zones, providing strong evidence for their magnetic nature.

Figs.~\ref{CORELLI}(i) and (j) show $(H,-H,L)$-maps for the $x=0.55$ FCT sample at 7~K and 250~K, respectively. Consistent with observations described so far, the $(\frac{1}{3},-\frac{1}{3})$ peaks persist at 250~K and are clearly detectable in higher Brillouin zones, whereas the $(\frac{1}{2},-\frac{1}{2})$ peaks disappear at 250~K and are limited to small momenta. In addition, it can be directly seen that the integer-$L$ $(\frac{1}{3},-\frac{1}{3})$ peaks occur at slightly smaller momenta compared to the half-integer-$L$ $(\frac{1}{3},-\frac{1}{3})$ peaks. This is consistent with the HB-1A data in Fig.~\ref{FigSS_H}, and is a result of the integer-$L$ peaks being associated with FCT~III, which has a slighter larger in-plane $d$-spacing compared to FCT~II [Fig.~\ref{phase_separation}(a)]. These results from the CORELLI data are also confirmed in TOPAZ measurements of a $x=0.55$ sample at 100~K.
   
\begin{figure}
	\includegraphics[width=1\columnwidth]{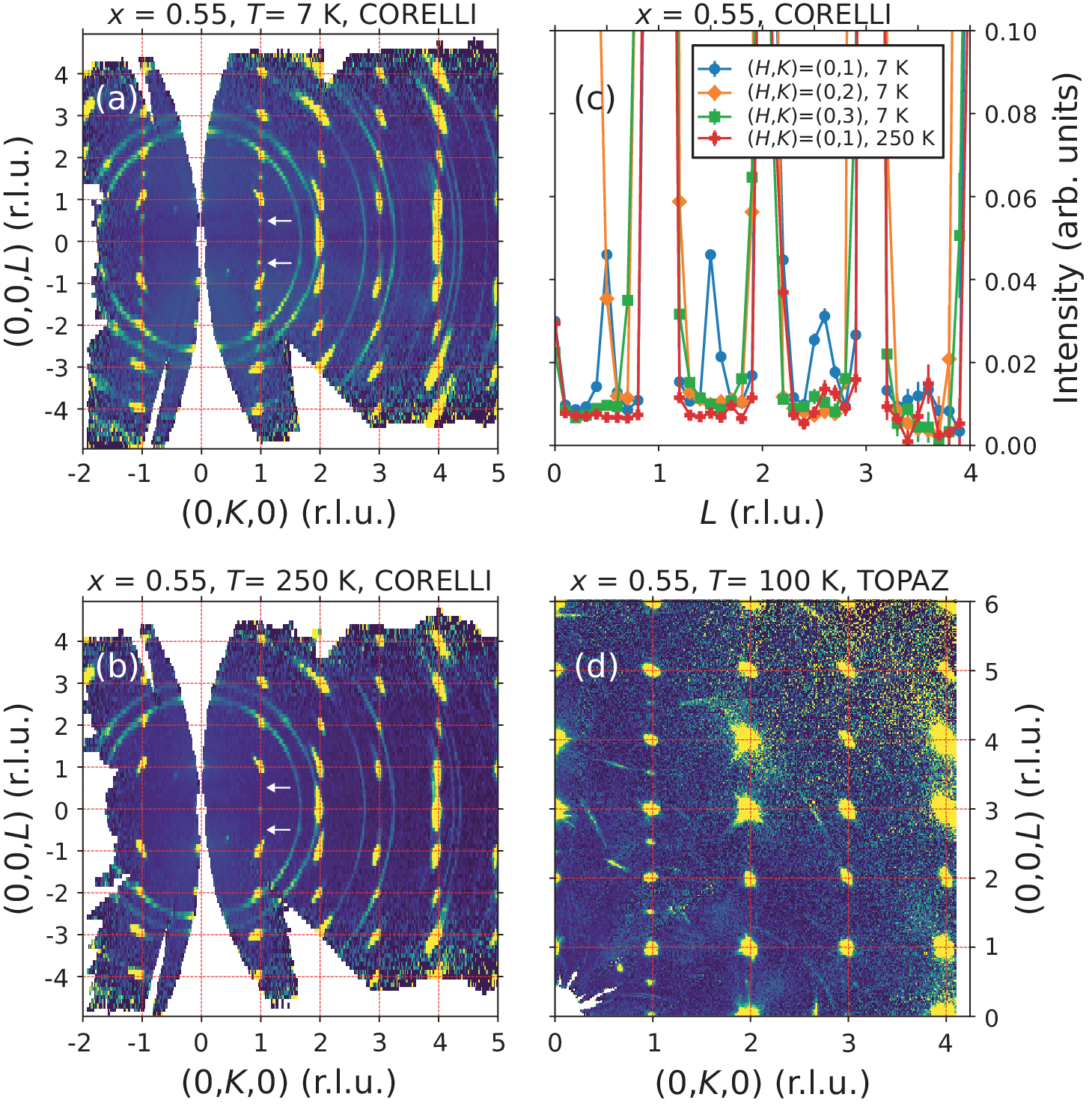} \protect\caption{$(0,K,L)$-maps for a $x=0.55$ FCT sample at (a) 7~K and (b) 250K. The maps are obtained by binning $H$ within $\pm0.025$. White arrows highlight $(0,1,\pm\frac{1}{2})$, where sharp magnetic peaks are observed. (c) Comparison of cuts along $L$, obtained by binning $H$ and $K$ within $\pm0.025$ of the center position. (d) $(0,K,L)$-map for a $x=0.55$ FCT sample at 100~K. The data has been symmetrized by applying the $H0L$, $HK0$, and $0KL$ mirror planes, and the map is obtained by binning $H$ within $\pm0.005$. \ys{Data in this figure were measured for FCT samples (Growth~B) using CORELLI and TOPAZ.}
	}
	\label{Neel}
\end{figure}  

\subsection{Magnetic order associated with FCT~III}

The half-integer-$L$ $(H,K)$-maps of the $x=0.55$ sample also reveal $(1,0)$/$(0,1)$ peaks that are present at 7~K but not at 250~K [Figs.~\ref{CORELLI}(c), (d), (g), (h)].  The $(0,1)$ peaks are further confirmed in $(0,K,L)$-maps at 7~K and 250~K [Figs.~\ref{Neel}(a) and (b)]. These data show that (i) the $(0,1)$ peaks appear systematically at half-integer-$L$ positions, (ii) mostly disappear at 250~K, and (iii) equivalent peaks are not detected at $(0,2)$, $(0,3)$, or $(0,4)$. Observations (ii) and (iii) can also be seen in $L$-cuts of the CORELLI data, shown in Fig.~\ref{Neel}(c). 
These behaviors suggest the half-integer-$L$ $(1,0)$/$(0,1)$ peaks are magnetic. Similar behaviors are also seen in measurements using TOPAZ at 100~K [Fig.~\ref{Neel}(d)], further indicating that while these peaks mostly disappear at 250~K, they persist up to at least 100~K.

In addition to the half-integer-$L$ $(1,0)/(0,1)$ peaks, Figs.~\ref{CORELLI}(c), (d), (g), (h) also reveal that the half-integer-$L$ $(\frac{1}{3},\frac{2}{3})$ and $(\frac{2}{3},\frac{1}{3})$ peaks vary significantly in intensity between 7~K and 250~K. This points to the presence of magnetic peaks at these positions. Given that the half-integer-$L$ $(1,0)/(0,1)$ and $(\frac{2}{3},\frac{1}{3})$ peaks are sharp in momentum and weaken or disappear upon warming to 250~K, they likely have the same origin. 

\begin{figure}
	\includegraphics[width=1\columnwidth]{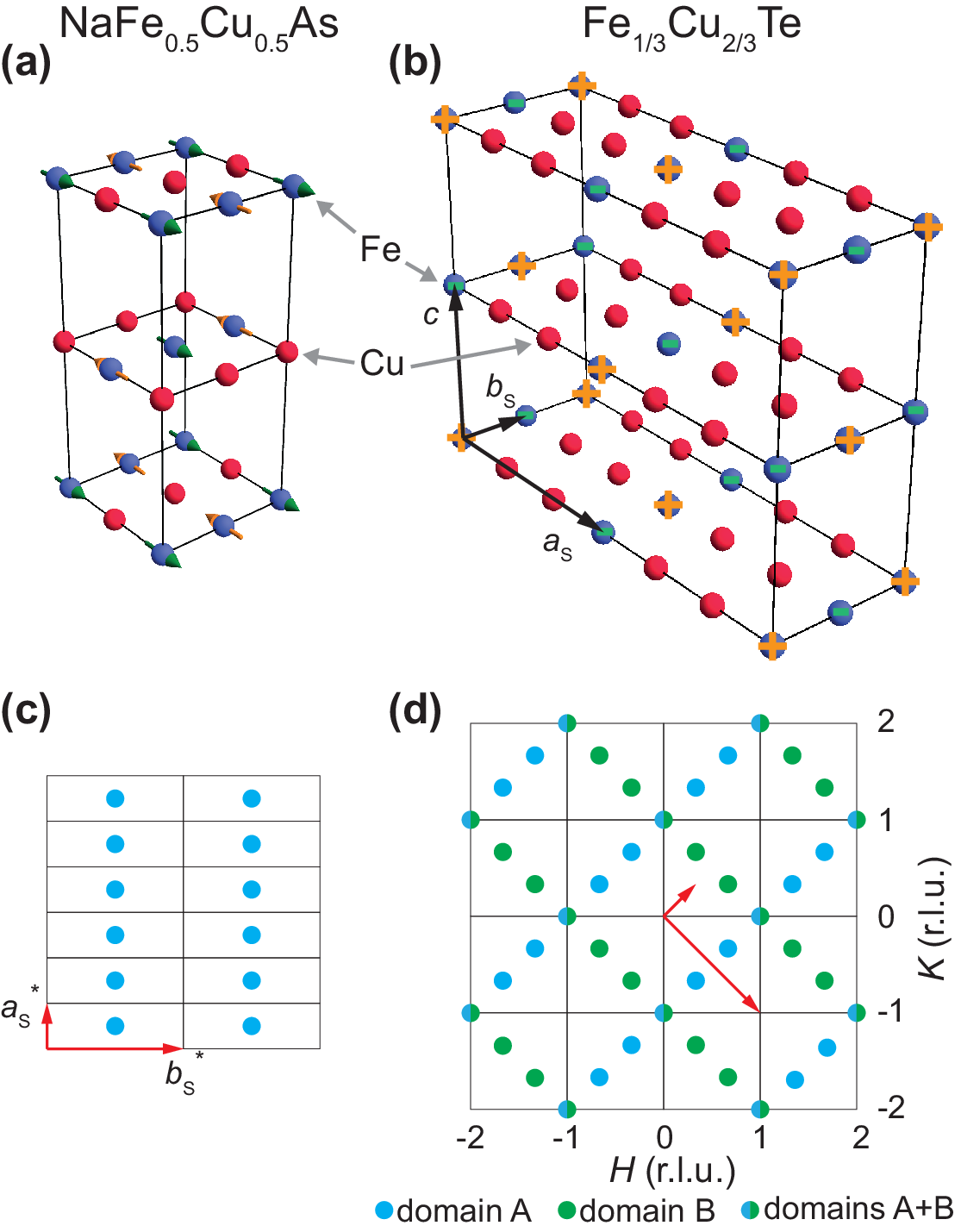} \protect\caption{Schematic crystal and magnetic structures of (a) NaFe$_{0.5}$Cu$_{0.5}$As and (b) Fe$_{1/3}$Cu$_{2/3}$Te, with only Fe and Cu atoms shown. The `$+$' and `$-$' symbols represent relative spin orientations of the Fe moments. (c) The expected magnetic peak positions for Fe$_{1/3}$Cu$_{2/3}$Te, in the reciprocal lattice associated with the superstructure unit cell spanned by $a_{\rm s}$ and $b_{\rm s}$ in panel (b). The magnetic peaks appear at $(\frac{1}{2},\frac{1}{2})_{\rm s}$ and equivalent positions, because the magnetic structure is Neel-type. (d) The magnetic scattering pattern of Fe$_{1/3}$Cu$_{2/3}$Te, obtained from (c) by translating from the superstructure unit cell spanned by $a_{\rm s}$ and $b_{\rm s}$ to the 2-Fe/Cu unit cell in Fig.~\ref{Fig1}(a), and considering the presence of a domain rotated by 90 degrees.
	}
	\label{FeCu2Te3}
\end{figure}

Considering the mSRO signal at half-integer-$L$ $(\frac{1}{2}\pm\delta,\frac{1}{2}\pm\delta)$ appear in FCT samples with $x$ from 0.42 to 0.61, in all of which the half-integer-$L$ $(\frac{1}{3},\frac{1}{3})$ peaks due to FCT~II are detected, we identify the mSRO with FCT~II. This identification is consistent with the absence of both half-integer-$L$ $(\frac{1}{2}\pm\delta,\frac{1}{2}\pm\delta)$ magnetic peaks and half-integer-$L$ $(\frac{1}{3},\frac{1}{3})$ superstructure peaks in the $x=0.25$ sample [Table.~\ref{Tab1}]. The sharp half-integer-$L$ $(1,0)/(0,1)$, $(\frac{1}{3},\frac{2}{3})$, and $(\frac{2}{3},\frac{1}{3})$ magnetic peaks in the $x=0.55$ sample can then be identified with the inter-grown FCT~III phase, and is supported by the relatively simple model described below [Fig.~\ref{FeCu2Te3}(b)], which accounts for both the superstructure and magnetic peaks in FCT~III.

In the model shown in Fig.~\ref{FeCu2Te3}(b), atoms on the interstitial site are ignored, and Fe-chains are separated by Cu-ladders, leading to the composition Fe$_{1/3}$Cu$_{2/3}$Te. Fe-Cu ordering in this structure only expands the unit cell in the $ab$-plane but not along the $c$-axis, and accounts for the $(\frac{1}{3},\frac{1}{3})$ superstructure peaks that appear only at integer-$L$ positions.
In the superstructure unit cell, which contains only a single Fe atom, the magnetic moments exhibit AFM alignment along $a_{\rm s}$, $b_{\rm s}$ and $c$ (Neel-type magnetic order), which results in magnetic peaks at $(\frac{1}{2},\frac{1}{2})_{\rm s}$ positions in the reciprocal space expanded by $a_{\rm s}^*$ and $b_{\rm s}^*$ [Fig.~\ref{FeCu2Te3}(c)]. Converting from the scattering pattern in Fig.~\ref{FeCu2Te3}(c) to the reciprocal space associated with the 2-Fe/Cu unit cell in Fig.~\ref{Fig1}(a), and by further considering a 90 degrees rotated twin domain, leads to the magnetic scattering pattern shown in Fig.~\ref{FeCu2Te3}(d), with magnetic peaks at $(\frac{1}{3},\frac{2}{3})$, $(\frac{2}{3},\frac{1}{3})$ and $(1,0)$ positions. The magnetic peaks appear at half-integer-$L$ positions, due to an AFM alignment of moments along the $c$-axis.  

The model in Fig.~\ref{FeCu2Te3}(b) predicts that
magnetic peaks only appear along lines with odd values of $H\pm K$, with $+$ and $-$ corresponding to two domains rotated by 90 degrees [domains B and A in Fig.~\ref{FeCu2Te3}(d), respectively]. 
The half-integer-$L$ $(H,K)$-maps in Figs.~\ref{CORELLI}(c), (d), (g), (h) agree remarkably well with the scattering pattern in Fig.~\ref{FeCu2Te3}(d). In particular, temperature-dependent peaks are seen at $(0,1)$ and $(1,2)$, but not at $(0,2)$ and $(-1,1)$; the $(-\frac{1}{3},\frac{2}{3})$ and $(-\frac{2}{3},\frac{1}{3})$ peaks vary strongly with temperature, but the $(-\frac{1}{3},\frac{1}{3})$ peak hardly changes in intensity between 7~K and 250~K; peaks on the $H+K=1$ line [solid gray bands in Figs.~\ref{CORELLI}(c) and (d)] vary significantly with temperature, but peaks on the $H+K=0$ line [dashed gray bands in Figs.~\ref{CORELLI}(c) and (d)] hardly change in intensity between 7~K and 250~K.

The structural and magnetic model in Fig.~\ref{FeCu2Te3}(b) proposed for Fe$_{1/3}$Cu$_{2/3}$Te is remarkably similar to that of NaFe$_{0.5}$Cu$_{0.5}$As [Fig.~\ref{FeCu2Te3}(a)] \cite{Song2016}, both featuring AFM Fe chains separated by Cu atoms. In the proposed structure of Fe$_{1/3}$Cu$_{2/3}$Te, the magnetic peaks at $(\frac{1}{3},\frac{2}{3})$, $(\frac{2}{3},\frac{1}{3})$ arise from superstructure domains that order at integer-$L$ $(\frac{1}{3},-\frac{1}{3})$ positions, which have Fe chains along $(110)$. In NaFe$_{0.5}$Cu$_{0.5}$As, magnetic peaks at $(\frac{1}{2},\frac{1}{2})$ are associated with superstructure domains that order at $(\frac{1}{2},-\frac{1}{2})$, with Fe chains along $(110)$ \cite{Song2016}.

\subsection{Exploration of FCT phases via first-principles calculations}
\begin{figure}
	\includegraphics[width=1\columnwidth]{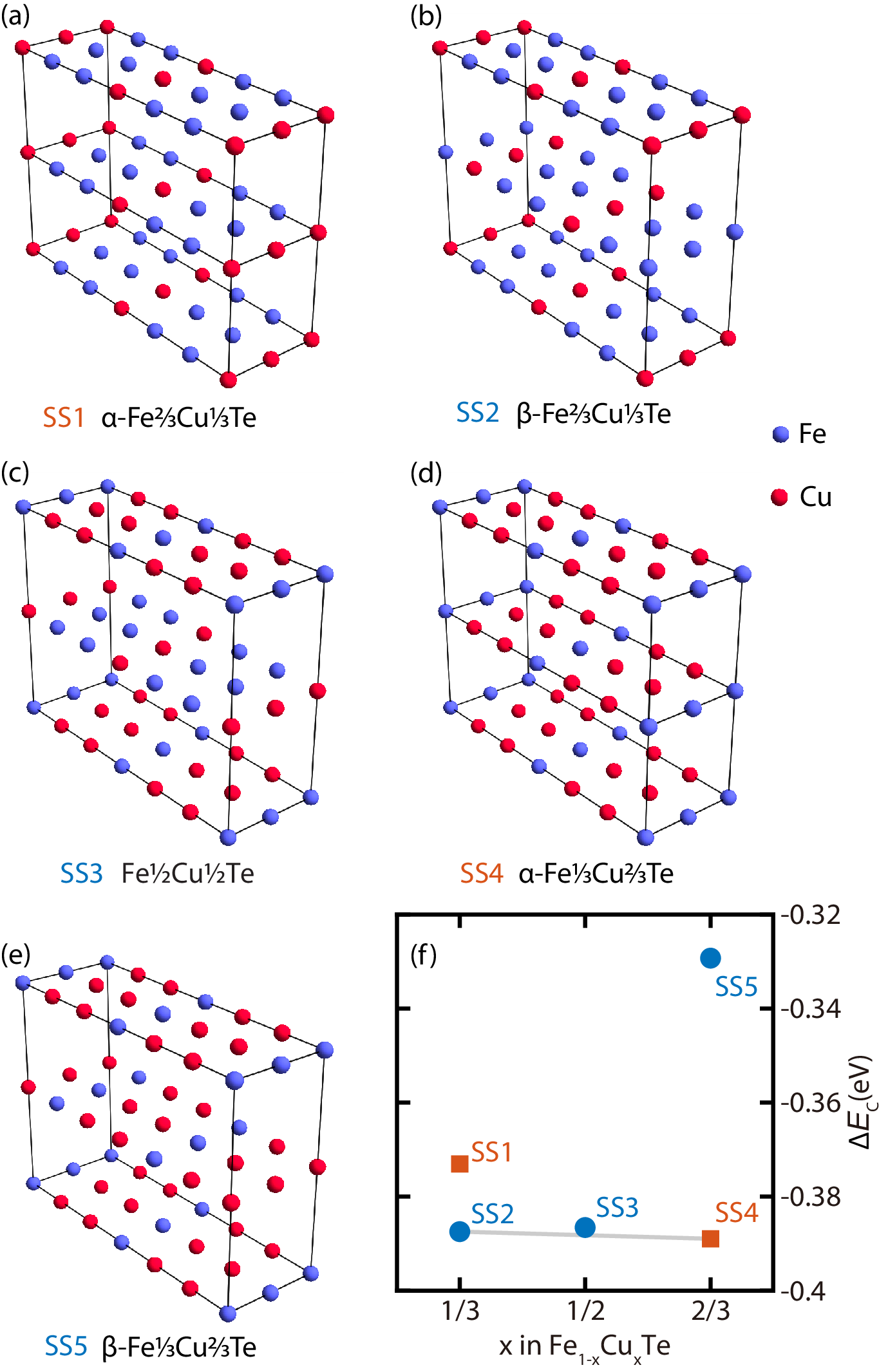} \protect\caption{
	(a)-(e) The 5 candidate FCT structures considered in DFT calculations, with the interstitial site ignored. Only Fe and Cu atoms shown. (f) The formation energy $\Delta E_{\rm c}$ for the 5 candidate FCT structures, as a function of the Cu-content $x$. The circle and square symbols represent superstructures that do and do not double the unit cell along the $c$-axis. The solid gray line represents $\Delta E_{\rm c}$ of the SS2/SS4 mixture, which is slightly below $\Delta E_{\rm c}$ of SS3.
	}
	\label{theory}
\end{figure}

To understand the structures of FCT~II and FCT~III, we studied 5 candidate stoichiometric FCT superstructures via first-principles calculations, without considering occupancy of the interstitial site. These superstructures exhibit $\sqrt{2}\times3\sqrt{2}$ expansions of the unit cell in the $ab$-plane relative to $P4/nmm$ FeTe, and include $\alpha$-Fe$_{2/3}$Cu$_{1/3}$Te, $\beta$-Fe$_{2/3}$Cu$_{1/3}$Te, Fe$_{1/2}$Cu$_{1/2}$Te, $\alpha$-Fe$_{1/3}$Cu$_{2/3}$Te, and $\beta$-Fe$_{1/3}$Cu$_{2/3}$Te [Figs.~\ref{theory}(a)-(e), SS1-SS5]. The $\alpha$ phases are AA-stacked with superstructure peaks at integer-$L$, whereas the $\beta$ phases are AB-stacked with superstructure peaks at half-integer-$L$. Fe$_{1/2}$Cu$_{1/2}$Te consists of alternating layers with Fe:Cu=1:2 and 2:1, with superstructure peaks at half-integer-$L$.

We define the formation energies of these compounds as $\Delta E_{\rm c}({\rm SS}i)= E({\rm SS}i)-((1-x_i) E_{\rm FeTe}+x_i E_{\rm CuTe})$ ($i=1,\cdots,5$), where $x_i$ is the Cu-content for SS$i$, $E({\rm SS}i)$ is the energy per formula unit for SS$i$ in DFT calculations, and $E_{\rm FeTe}$ and $E_{\rm CuTe}$ are the energies of $P4/nmm$ FeTe and CuTe. $\Delta E_{\rm c}$ for the 5 superstructures are shown in Fig.~\ref{theory}(f), revealing SS1 and SS5 to be energetically unfavorable. The gray line defines the lowest energy of Fe$_{1-x}$Cu$_x$Te compounds for $\frac{1}{3}\leq x\leq\frac{2}{3}$, when the 5 superstructures in Figs.~\ref{theory}(a)-(e) are considered. As can be seen, SS2 and SS4 fall on the gray line, whereas SS3 has an energy slightly above the gray line.

These first-principles results are consistent with our experimental observation of two inter-grown phases in the FCT phase diagram. Particularly, SS4 is identical to the structure for FCT~III inferred from experimental data [Fig.~\ref{FeCu2Te3}(b)], which accounts for both the integer-$L$ superstructure peaks and the sharp half-integer-$L$ magnetic peaks in the $x=0.55$ FCT sample [Figs.~\ref{CORELLI} and ~\ref{Neel}]. On the other hand, either SS2 [AB-stacked Fe-ladders separated by Cu-chains] or SS3 [alternating Fe-chains and -ladders separated by Cu-ladders and -chains] may correspond to the FCT~II phase with half-integer-$L$ $(\frac{1}{3},\frac{1}{3})$ superstructure peaks and the half-integer-$L$ $(\frac{1}{2}\pm\delta,\frac{1}{2}\pm\delta)$ mSRO peaks. This is because although the energy of SS3 is slightly above the SS2 and SS4 mixture [gray line in Fig.~\ref{theory}(f)], this energy ($\sim1.5$~meV) is too small to rule it out in the FCT phase diagram. Although our DFT calculations do not uniquely identify a superstructure for the FCT~II phase, the two candidates structures both contain Fe-ladders.

\section{Discussion}

\begin{figure}
	\includegraphics[width=1\columnwidth]{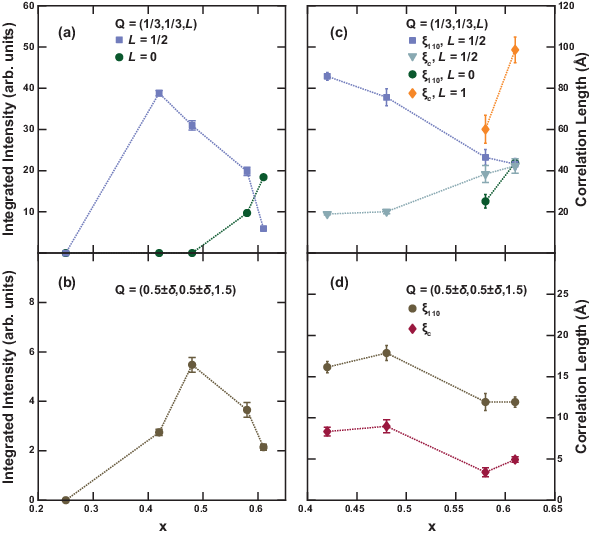} \protect\caption{Doping dependence of (a) $(\frac{1}{3},\frac{1}{3},L)$ superstructure integrated intensities, (b) $(\frac{1}{2}\pm\delta,\frac{1}{2}\pm\delta,\frac{3}{2})$ magnetic peak integrated intensities, (c) $(\frac{1}{3},\frac{1}{3},L)$ superstructure correlation lengths, and (d) $(\frac{1}{2}\pm\delta,\frac{1}{2}\pm\delta,\frac{3}{2})$ magnetic peak correlation lengths. The superstructure correlation lengths are obtained from fits in Fig.~\ref{compare_CL}, and the magnetic correlation lengths are obtained from fits in Figs.~\ref{Fig_mag}(c) and (d). Resolution effects have not been considered, and the correlation lengths should be regarded as lower limits. 
	}
	\label{xdep}
\end{figure}

The $x=0.25$, 0.42, 0.48, 0.58, and 0.61 samples (Growth A) were measured on HB-1A using identical setups, the corresponding data in Figs.~\ref{Fig_mag}, \ref{FigSS_H}, \ref{FigSS_L} are normalized by sample mass, and can be quantitatively compared. The integrated intensities for the $L=0$ and $L=\frac{1}{2}$ superstructure peaks obtained from scans along $(110)$ are shown in Fig.~\ref{xdep}(a). The $L=\frac{1}{2}$ peaks are absent in the $x=0.25$ sample, become maximized in the $x=0.42$ and 0.48 samples, and weaken in the $x=0.58$ and $0.61$ samples. On the other hand, the $L=0$ peaks are absent in the $x=0.25$, 0.42, and 0.48 samples, first appears in the $x=0.58$ sample, and becomes more intense in the $x=0.61$ sample. Such an evolution suggests a volume-wise competition between FCT~II modulated by half-integer-$L$ superstructure peaks, and FCT~III modulated by integer-$L$ superstructure peaks.

Fig.~\ref{xdep}(b) shows the mSRO intensities as a function of $x$, obtained by integrating the scans in Fig.~\ref{Fig_mag}(c). The magnetic signal first appears in the $x=0.42$ sample, becomes more intense in the $0.48$ sample, and then decreases with further increase of $x$. Such an evolution with $x$ is similar to the half-integer-$L$ $(\frac{1}{3},\frac{1}{3})$ superstructure peak, and provides evidence that the mSRO around the stripe-type vector is associated with FCT~II.

The superstructure scans at $(\frac{1}{3},\frac{1}{3},0)$ and $(\frac{1}{3},\frac{1}{3},\frac{1}{2})$ are fit to Lorentzian peaks [Fig.~\ref{compare_CL}], with the extracted correlation lengths shown in Fig.~\ref{xdep}(c). For the half-integer-$L$ $(\frac{1}{3},\frac{1}{3})$ peak, the in-plane and out-of-plane correlation lengths are highly anisotropic in the $x=0.42$ and 0.48 samples, with $\xi_{110}\approx80$~{\AA} and $\xi_{c}\approx20$~{\AA}. Increasing $x$ towards 0.58 and 0.62 leads to a reduction in $\xi_{110}$ and an enhancement in $\xi_c$, so that both are around $40$~{\AA}. For the integer-$L$ superstructure peak, both $\xi_{110}$ and $\xi_c$ are enhanced when $x$ is increased from 0.58 to 0.61. In particular, $\xi_{c}$ for the integer-$L$ superstructure peak in the $x=0.61$ sample reaches $\sim100$~{\AA}, and is (or close to) resolution-limited, with a similar width as a main Bragg peak [Fig.~\ref{phase_separation}(b)]. 

The in-plane magnetic correlation lengths are obtained by fitting the data in Fig.~\ref{Fig_mag}(c) to Eq.~\ref{twoLorentz}, and the out-of-plane magnetic correlation lengths are obtained by fitting the data in Fig.~\ref{Fig_mag}(d) to a single Lorentzian peak. The extracted magnetic correlation lengths $\xi_{110}$ are roughly in the range $12-18$~{\AA}, and $\xi_c$ roughly in the range $4-9$~{\AA} [Fig.~\ref{xdep}(d)], neither changing significantly with $x$, consistent with the almost overlapping scaled temperature dependence in Fig.~\ref{Fig_mag}(f).
The $x$-dependence of the magnetic correlation length contrasts with behaviors of the superstructure correlations lengths, and may result from the former being much shorter, such that it is insensitive to changes in the latter. 

The presence of inter-grown phases and significant occupation of the interstitial Fe/Cu site [Table~\ref{Tab1}] in FCT are likely important in accounting for the highly varied sample properties reported in the literature \cite{Vaipolin1992,Llanos1995,Rivas1998,Lamarche1998,GonzalezJimenez1999,Rivas2001,Dzhabbarov2004,Abdullaev2006,Zocco2012,Popov2011}. To make further progress in understanding the FCT phase diagram, it is important to synthesize pure phases of the FCT~II and FCT~III with minimal interstitial Fe/Cu atoms. 

\ys{The observation of mSRO around the stripe-type vector in FCT~II demonstrates the robustness of stripe-type magnetism in diluted iron pnictides and chalcogenides, despite atomic orderings that vary across systems. Magnetic ordering at the stripe vector is observed in both NaFe$_{1-x}$Cu$_{x}$As  and Ba(Fe$_{1-x}$Cu$_x$)$_2$As$_2$, with Fe and Cu ordering into chains in the former and disordered in the latter \cite{Song2016,WWang2017}. The atomic ordering between Fe and Ag in KFe$_{0.8}$Ag$_{1.2}$Te$_2$ leads to $2\times2$ Fe blocks, and while long-range magnetic order occurs at an incommensurate vector, the spins within each $2\times2$ block form a stripe-like configuration \cite{YSong2019_1}. Given these materials are semiconducting or semiconducting-like, their common magnetism should arise from local moments, and suggest that localized electronic degrees of freedom may be important for stripe-type magnetism in the FeSCs.}

\ys{Our discovery of superstructures in FCT underscore the potential of magnetically diluted iron pnictides and chalcogenides as platforms for realizing low-dimensional correlated electrons and quantum magnetism. In addition to Fe-Cu ordering in NaFe$_{1-x}$Cu$_{x}$As that leads to Fe chains \cite{Song2016} and Fe-Ag ordering in KFe$_{0.8}$Ag$_{1.2}$Te$_2$ that leads to $2\times2$ Fe blocks exhibiting nematicity \cite{YSong2019_1,YSong2019_2}, this work shows that Fe-Cu ordering in FCT may lead to Fe chains or ladders.}

\ys{The possibility of FCT~II realizing Fe-ladders is particularly interesting, given that superconductivity has been found in pressurized Fe-ladder compounds BaFe$_2$S$_3$ and BaFe$_2$Se$_3$ \cite{Takahashi2015,Yamauchi2015,JYing2017}. 
Such low-dimensional systems offer an ideal ground for studying the physics of strongly correlated electrons, since experimental comparisons with realistic models are possible \cite{Dagotto1996,Herbrych2018,Wu2019,Chen2021,CChen2023_PRR,CChen2023_NC}. 
In addition, as single crystals of FCT can be readily made, it offers a potential route towards probing the spin dynamics in multi-orbital chain or ladder systems, whereas the spin dynamics of 123 Fe-ladder systems were mostly carried out on powder samples \cite{Mourigal2015,MWang2016,MWang2017}. In the 123 Fe-ladder systems, Fe stoichiometry and sample quality is found to be important for a pressure-induced superconducting state \cite{HSun2020}. In this regard, the short-range nature of superstructure and magnetic peaks, the presence of a substantial amount interstitial Fe/Cu atoms, and the presence of the FCT~III phase, may be detrimental for achieving a superconducting state. A study of FCT with $x=0.5$ under pressures up to 34~GPa did not find superconductivity \cite{Zocco2012}.}


In summary, by carrying out a systematic study of the (Fe$_{1-x}$Cu$_x$)$_{1+y}$Te series using neutron scattering, we discover integer-$L$ and half-integer-$L$ $(\frac{1}{3},\frac{1}{3})$ superstructures, associated with two distinct phases (FCT~II and ~III respectively). Diffuse half-integer-$L$ $(\frac{1}{2}\pm\delta,\frac{1}{2}\pm\delta)$ ($\delta\approx0.05$) magnetic peaks are detected around the stripe-type ordering vector, identified with the FCT~II phase. Sharp half-integer-$L$ $(\frac{1}{3},\frac{2}{3})$, $(\frac{2}{3},\frac{1}{3})$ and $(1,0)$ magnetic peaks are observed in a $x=0.55$ sample, resulting from the FCT~III phase inter-grown with FCT~II. We explore possible structures of FCT~II and FCT~III via first-principles calculations, finding that FCT~III consists of Fe-chains and FCT~II contains Fe-ladders. The commonality of stripe-type magnetism in several magnetically diluted Fe pnictide and chalcogenide compounds indicate such magnetism could arise from localized electronic degrees of freedom. Furthermore, our findings highlight magnetically diluted Fe pnictides and chalcogenides as promising platforms for studying low-dimensional correlated electrons and quantum magnetism.


The work at Zhejiang University was supported by the Pioneer and Leading Goose R\&D Program of Zhejiang (2022SDXHDX0005), the National Key R\&D Program of China (No.~2022YFA1402200), the Key R\&D Program of Zhejiang Province, China (2021C01002), and the National Science Foundation of China (No.~12274363 and No.~12274364). The work at University of California, Berkeley and Lawrence Berkeley National Laboratory was supported by the Office of Science, Office of BES, Materials Sciences and Engineering Division, of the U.S. DOE under Contract No. DE-AC02-05-CH11231 within the Quantum Materials Program (KC2202). A portion of this research used resources at the High Flux Isotope Reactor (HFIR) and Spallation Neutron Source (SNS), which are DOE Office of Science User Facilities operated by the Oak Ridge National Laboratory (ORNL).

\bibliography{bibfile}

@article{CChen2023_PRR,
	title = {Role of electron-phonon coupling in excitonic insulator candidate ${\mathrm{Ta}}_{2}{\mathrm{NiSe}}_{5}$},
	author = {Chen, Cheng and Chen, Xiang and Tang, Weichen and Li, Zhenglu and Wang, Siqi and Ding, Shuhan and Kang, Zhibo and Jozwiak, Chris and Bostwick, Aaron and Rotenberg, Eli and Hashimoto, Makoto and Lu, Donghui and Ruff, Jacob P. C. and Louie, Steven G. and Birgeneau, Robert J. and Chen, Yulin and Wang, Yao and He, Yu},
	journal = {Phys. Rev. Res.},
	volume = {5},
	issue = {4},
	pages = {043089},
	numpages = {16},
	year = {2023},
	month = {Oct},
	publisher = {American Physical Society},
	doi = {10.1103/PhysRevResearch.5.043089},
	url = {https://link.aps.org/doi/10.1103/PhysRevResearch.5.043089}
}

@article{CChen2023_NC,
	title = {Anomalous excitonic phase diagram in band-gap-tuned Ta2Ni(Se, S)5},
	volume = {14},
	ISSN = {2041-1723},
	url = {http://dx.doi.org/10.1038/s41467-023-43365-1},
	DOI = {10.1038/s41467-023-43365-1},
	number = {1},
	journal = {Nature Communications},
	publisher = {Springer Science and Business Media LLC},
	author = {Chen,  Cheng and Tang,  Weichen and Chen,  Xiang and Kang,  Zhibo and Ding,  Shuhan and Scott,  Kirsty and Wang,  Siqi and Li,  Zhenglu and Ruff,  Jacob P. C. and Hashimoto,  Makoto and Lu,  Dong-Hui and Jozwiak,  Chris and Bostwick,  Aaron and Rotenberg,  Eli and da Silva Neto,  Eduardo H. and Birgeneau,  Robert J. and Chen,  Yulin and Louie,  Steven G. and Wang,  Yao and He,  Yu},
	year = {2023},
	month = nov 
}

@article{Kresse1993,
	title = {Ab initio molecular dynamics for liquid metals},
	author = {Kresse, G. and Hafner, J.},
	journal = {Phys. Rev. B},
	volume = {47},
	issue = {1},
	pages = {558--561},
	numpages = {0},
	year = {1993},
	month = {Jan},
	publisher = {American Physical Society},
	doi = {10.1103/PhysRevB.47.558},
	url = {https://link.aps.org/doi/10.1103/PhysRevB.47.558}
}

@article{Kresse1999,
	title = {From ultrasoft pseudopotentials to the projector augmented-wave method},
	author = {Kresse, G. and Joubert, D.},
	journal = {Phys. Rev. B},
	volume = {59},
	issue = {3},
	pages = {1758--1775},
	numpages = {0},
	year = {1999},
	month = {Jan},
	publisher = {American Physical Society},
	doi = {10.1103/PhysRevB.59.1758},
	url = {https://link.aps.org/doi/10.1103/PhysRevB.59.1758}
}

@article{Blochl1994,
	title = {Projector augmented-wave method},
	author = {Bl\"ochl, P. E.},
	journal = {Phys. Rev. B},
	volume = {50},
	issue = {24},
	pages = {17953--17979},
	numpages = {0},
	year = {1994},
	month = {Dec},
	publisher = {American Physical Society},
	doi = {10.1103/PhysRevB.50.17953},
	url = {https://link.aps.org/doi/10.1103/PhysRevB.50.17953}
}

@article{Perdew1996,
	title = {{Generalized Gradient Approximation Made Simple}},
	author = {Perdew, John P. and Burke, Kieron and Ernzerhof, Matthias},
	journal = {Phys. Rev. Lett.},
	volume = {77},
	issue = {18},
	pages = {3865--3868},
	numpages = {0},
	year = {1996},
	month = {Oct},
	publisher = {American Physical Society},
	doi = {10.1103/PhysRevLett.77.3865},
	url = {https://link.aps.org/doi/10.1103/PhysRevLett.77.3865}
}

@article{Wen2015,
	doi = {10.1016/j.aop.2015.02.005},
	url = {https://doi.org/10.1016/j.aop.2015.02.005},
	year = {2015},
	month = jul,
	publisher = {Elsevier {BV}},
	volume = {358},
	pages = {92--107},
	author = {Jinsheng Wen},
	title = {Magnetic neutron scattering studies on the {Fe-based} superconductor system {Fe$_{1+y}$Te$_{1-x}$Se$_{x}$}},
	journal = {Annals of Physics}
}

@article{Helm2017,
	doi = {10.1088/1361-648x/aa73c1},
	url = {https://doi.org/10.1088/1361-648x/aa73c1},
	year = {2017},
	month = jun,
	publisher = {{IOP} Publishing},
	volume = {29},
	number = {28},
	pages = {285801},
	author = {T Helm and P N Valdivia and E Bourret-Courchesne and J G Analytis and R J Birgeneau},
	title = {The influence of magnetic order on the magnetoresistance anisotropy of {Fe$_{1+\ensuremath{\delta}-x}$Te}},
	journal = {Journal of Physics: Condensed Matter}
}

@article{Vaipolin1992,
	doi = {10.1088/0953-8984/4/40/016},
	url = {https://doi.org/10.1088/0953-8984/4/40/016},
	year = {1992},
	month = oct,
	publisher = {{IOP} Publishing},
	volume = {4},
	number = {40},
	pages = {8035--8038},
	author = {A A Vaipolin and S A Kijaev and L V Kradinova and A M Polubotko and V V Popov and V D Prochukhan and Yu V Rud and V E Skoriukin},
	title = {Investigation of the gapless state in {CuFeTe$_{2}$}},
	journal = {Journal of Physics: Condensed Matter}
}

@article{Llanos1995,
	doi = {10.1016/0925-8388(94)01340-3},
	url = {https://doi.org/10.1016/0925-8388(94)01340-3},
	year = {1995},
	month = feb,
	publisher = {Elsevier {BV}},
	volume = {217},
	number = {2},
	pages = {250--252},
	author = {Jaime Llanos and Carlos Mujica},
	title = {Synthesis and characterization of a new copper iron telluride},
	journal = {Journal of Alloys and Compounds}
}

@article{Rivas1998,
	title={M{\"o}ssbauer measurements in {CuFeTe$_{2}$}},
	doi = {10.1023/a:1012612808577},
	url = {https://doi.org/10.1023/a:1012612808577},
	year = {1998},
	publisher = {Springer Science and Business Media {LLC}},
	volume = {113},
	number = {1/4},
	pages = {493--498},
	author = {A. Rivas and F. Gonzalez-Jimenez and L. D'Onofrio and E. Jaimes and M. Quintero and J. Gonzalez},
	journal = {Hyperfine Interactions}
}

@article{Lamarche1998,
	doi = {10.1016/s0304-8853(97)01110-4},
	url = {https://doi.org/10.1016/s0304-8853(97)01110-4},
	year = {1998},
	month = jul,
	publisher = {Elsevier {BV}},
	volume = {186},
	number = {1-2},
	pages = {121--128},
	author = {A.-M Lamarche and J.C Woolley and G Lamarche and I.P Swainson and T.M Holden},
	title = {Structure and magnetic properties of the ternary compound copper iron telluride},
	journal = {Journal of Magnetism and Magnetic Materials}
}

@article{GonzalezJimenez1999,
	doi = {10.1016/s0921-4526(98)00930-2},
	url = {https://doi.org/10.1016/s0921-4526(98)00930-2},
	year = {1999},
	month = jan,
	publisher = {Elsevier {BV}},
	volume = {259-261},
	pages = {987--989},
	author = {F. Gonzalez-Jimenez and E. Jaimes and A. Rivas and L. D{\textquotesingle}Onofrio and J. Gonzalez and M. Quintero},
	title = {{New spin-density waves systems:: Cu and Fe selenides and tellurides}},
	journal = {Physica B: Condensed Matter}
}

@article{Rivas2001,
	title={{SDW in the 2D Compound {CuFeTe$_{2}$}}},
	doi = {10.1023/a:1013886532458},
	url = {https://doi.org/10.1023/a:1013886532458},
	year = {2001},
	publisher = {Springer Science and Business Media {LLC}},
	volume = {134},
	number = {1},
	pages = {115--122},
	author = {A. Rivas and F. Gonzalez-Jimenez and L. D{\textquotesingle}Onofrio and E. Jaimes and M. Quintero and J. Gonzalez},
	journal = {Hyperfine Interactions}
}

@article{Dzhabbarov2004,
	doi = {10.1134/1.1828150},
	url = {https://doi.org/10.1134/1.1828150},
	year = {2004},
	month = nov,
	publisher = {Pleiades Publishing Ltd},
	volume = {49},
	number = {6},
	pages = {1038--1041},
	author = {A. I. Dzhabbarov and S. K. Orudzhev and G. G. Guseinov and N. F. Gakhramanov},
	title = {Growth, structure, and magnetic properties of {CuFeTe$_{2}$} single crystals},
	journal = {Crystallography Reports}
}

@article{Abdullaev2006,
	doi = {10.1134/s1063783406100039},
	url = {https://doi.org/10.1134/s1063783406100039},
	year = {2006},
	month = oct,
	publisher = {Pleiades Publishing Ltd},
	volume = {48},
	number = {10},
	pages = {1848--1852},
	author = {F. N. Abdullaev and T. G. Kerimova and G. D. Sultanov and N. A. Abdullaev},
	title = {Conductivity anisotropy and localization of charge carriers in {CuFeTe$_{2}$} single crystals with a layered structure},
	journal = {Physics of the Solid State}
}

@article{Popov2011,
	doi = {10.1134/s1063776111090093},
	url = {https://doi.org/10.1134/s1063776111090093},
	year = {2011},
	month = oct,
	publisher = {Pleiades Publishing Ltd},
	volume = {113},
	number = {4},
	pages = {683--691},
	author = {V. V. Popov and P. P. Konstantinov and Yu. V. Rud'},
	title = {Kinetic phenomena in zero-gap semiconductors {CuFeS$_{2}$} and {CuFeTe$_{2}$}: Effect of pressure and heat treatment},
	journal = {Journal of Experimental and Theoretical Physics}
}

@article{YSong2019_2,
	title = {{Strain-Induced Spin-Nematic State and Nematic Susceptibility Arising from {$2 \times 2$} Fe Clusters in {KFe$_{0.8}$Ag$_{1.2}$Te$_{2}$}}},
	author = {Song, Yu and Yuan, Dongsheng and Lu, Xingye and Xu, Zhijun and Bourret-Courchesne, Edith and Birgeneau, Robert J.},
	journal = {Phys. Rev. Lett.},
	volume = {123},
	issue = {24},
	pages = {247205},
	numpages = {6},
	year = {2019},
	month = {Dec},
	publisher = {American Physical Society},
	doi = {10.1103/PhysRevLett.123.247205},
	url = {https://link.aps.org/doi/10.1103/PhysRevLett.123.247205}
}

@article{YSong2019_1,
	title = {{Intertwined Magnetic and Nematic Orders in Semiconducting {KFe$_{0.8}$Ag$_{1.2}$Te$_{2}$}}},
	author = {Song, Yu and Cao, Huibo and Chakoumakos, B. C. and Zhao, Yang and Wang, Aifeng and Lei, Hechang and Petrovic, C. and Birgeneau, Robert J.},
	journal = {Phys. Rev. Lett.},
	volume = {122},
	issue = {8},
	pages = {087201},
	numpages = {6},
	year = {2019},
	month = {Feb},
	publisher = {American Physical Society},
	doi = {10.1103/PhysRevLett.122.087201},
	url = {https://link.aps.org/doi/10.1103/PhysRevLett.122.087201}
}

@article{Zocco2012,
	doi = {10.1088/0953-2048/25/8/084018},
	url = {https://doi.org/10.1088/0953-2048/25/8/084018},
	year = {2012},
	month = jul,
	publisher = {{IOP} Publishing},
	volume = {25},
	number = {8},
	pages = {084018},
	author = {D A Zocco and D Y T\"{u}t\"{u}n and J J Hamlin and J R Jeffries and S T Weir and Y K Vohra and M B Maple},
	title = {High pressure transport studies of the {LiFeAs} analogs {CuFeTe$_{2}$} and {Fe$_{2}$As}},
	journal = {Superconductor Science and Technology}
}

@article{HSun2020,
	title = {Nonsuperconducting electronic ground state in pressurized {BaFe$_{2}$S$_{3}$} and {BaFe$_{2}$S$_{2.5}$Se$_{0.5}$}},
	author = {Sun, Hualei and Li, Xiaodong and Zhou, Yazhou and Yu, Jia and Frandsen, Benjamin A. and Wu, Shan and Xu, Zhijun and Jiang, Sheng and Huang, Qingzhen and Bourret-Courchesne, Edith and Sun, Liling and Lynn, Jeffrey W. and Birgeneau, Robert J. and Wang, Meng},
	journal = {Phys. Rev. B},
	volume = {101},
	issue = {20},
	pages = {205129},
	numpages = {7},
	year = {2020},
	month = {May},
	publisher = {American Physical Society},
	doi = {10.1103/PhysRevB.101.205129},
	url = {https://link.aps.org/doi/10.1103/PhysRevB.101.205129}
}

@article{Mourigal2015,
	title = {{Block Magnetic Excitations in the Orbitally Selective Mott Insulator {BaFe$_{2}$Se$_{3}$}}},
	author = {Mourigal, M. and Wu, Shan and Stone, M. B. and Neilson, J. R. and Caron, J. M. and McQueen, T. M. and Broholm, C. L.},
	journal = {Phys. Rev. Lett.},
	volume = {115},
	issue = {4},
	pages = {047401},
	numpages = {5},
	year = {2015},
	month = {Jul},
	publisher = {American Physical Society},
	doi = {10.1103/PhysRevLett.115.047401},
	url = {https://link.aps.org/doi/10.1103/PhysRevLett.115.047401}
}

@article{MWang2016,
	title = {Spin waves and magnetic exchange interactions in the spin-ladder compound {RbFe$_{2}$Se$_{3}$}},
	author = {Wang, Meng and Yi, Ming and Jin, Shangjian and Jiang, Hongchen and Song, Yu and Luo, Huiqian and Christianson, A. D. and de la Cruz, C. and Bourret-Courchesne, E. and Yao, Dao-Xin and Lee, D. H. and Birgeneau, R. J.},
	journal = {Phys. Rev. B},
	volume = {94},
	issue = {4},
	pages = {041111},
	numpages = {5},
	year = {2016},
	month = {Jul},
	publisher = {American Physical Society},
	doi = {10.1103/PhysRevB.94.041111},
	url = {https://link.aps.org/doi/10.1103/PhysRevB.94.041111}
}

@article{MWang2017,
	title = {Strong ferromagnetic exchange interaction under ambient pressure in {BaFe$_{2}$S$_{3}$}},
	author = {Wang, Meng and Jin, S. J. and Yi, Ming and Song, Yu and Jiang, H. C. and Zhang, W. L. and Sun, H. L. and Luo, H. Q. and Christianson, A. D. and Bourret-Courchesne, E. and Lee, D. H. and Yao, Dao-Xin and Birgeneau, R. J.},
	journal = {Phys. Rev. B},
	volume = {95},
	issue = {6},
	pages = {060502},
	numpages = {6},
	year = {2017},
	month = {Feb},
	publisher = {American Physical Society},
	doi = {10.1103/PhysRevB.95.060502},
	url = {https://link.aps.org/doi/10.1103/PhysRevB.95.060502}
}

@article{Dagotto1996,
	doi = {10.1126/science.271.5249.618},
	url = {https://doi.org/10.1126/science.271.5249.618},
	year = {1996},
	month = feb,
	publisher = {American Association for the Advancement of Science ({AAAS})},
	volume = {271},
	number = {5249},
	pages = {618--623},
	author = {Elbio Dagotto and T. M. Rice},
	title = {{Surprises on the Way from One- to Two-Dimensional Quantum Magnets: The Ladder Materials}},
	journal = {Science}
}

@article{Wu2019,
	doi = {10.1007/s10948-019-05304-4},
	url = {https://doi.org/10.1007/s10948-019-05304-4},
	year = {2019},
	month = nov,
	publisher = {Springer Science and Business Media {LLC}},
	volume = {33},
	number = {1},
	pages = {143--158},
	author = {Shan Wu and Benjamin A. Frandsen and Meng Wang and Ming Yi and Robert Birgeneau},
	title = {{Iron-Based Chalcogenide Spin Ladder {BaFe$_{2}$X$_{3}$} (X = Se, S)}},
	journal = {Journal of Superconductivity and Novel Magnetism}
}

@article{Chen2021,
	doi = {10.1126/science.abf5174},
	url = {https://doi.org/10.1126/science.abf5174},
	year = {2021},
	month = sep,
	publisher = {American Association for the Advancement of Science ({AAAS})},
	volume = {373},
	number = {6560},
	pages = {1235--1239},
	author = {Zhuoyu Chen and Yao Wang and Slavko N. Rebec and Tao Jia and Makoto Hashimoto and Donghui Lu and Brian Moritz and Robert G. Moore and Thomas P. Devereaux and Zhi-Xun Shen},
	title = {{Anomalously strong near-neighbor attraction in doped 1D cuprate chains}},
	journal = {Science}
}

@article{Herbrych2018,
	doi = {10.1038/s41467-018-06181-6},
	url = {https://doi.org/10.1038/s41467-018-06181-6},
	year = {2018},
	month = sep,
	publisher = {Springer Science and Business Media {LLC}},
	volume = {9},
	number = {1},
	pages = {3736},
	author = {J. Herbrych and N. Kaushal and A. Nocera and G. Alvarez and A. Moreo and E. Dagotto},
	title = {{Spin dynamics of the block orbital-selective Mott phase}},
	journal = {Nature Communications}
}

@article{Takahashi2015,
	doi = {10.1038/nmat4351},
	url = {https://doi.org/10.1038/nmat4351},
	year = {2015},
	month = jul,
	publisher = {Springer Science and Business Media {LLC}},
	volume = {14},
	number = {10},
	pages = {1008--1012},
	author = {Hiroki Takahashi and Akira Sugimoto and Yusuke Nambu and Touru Yamauchi and Yasuyuki Hirata and Takateru Kawakami and Maxim Avdeev and Kazuyuki Matsubayashi and Fei Du and Chizuru Kawashima and Hideto Soeda and Satoshi Nakano and Yoshiya Uwatoko and Yutaka Ueda and Taku J. Sato and Kenya Ohgushi},
	title = {Pressure-induced superconductivity in the iron-based ladder material {BaFe$_{2}$S$_{3}$}},
	journal = {Nature Materials}
}

@article{Yamauchi2015,
	title = {{Pressure-Induced Mott Transition Followed by a 24-K Superconducting Phase in {BaFe$_{2}$S$_{3}$}}},
	author = {Yamauchi, Touru and Hirata, Yasuyuki and Ueda, Yutaka and Ohgushi, Kenya},
	journal = {Phys. Rev. Lett.},
	volume = {115},
	issue = {24},
	pages = {246402},
	numpages = {5},
	year = {2015},
	month = {Dec},
	publisher = {American Physical Society},
	doi = {10.1103/PhysRevLett.115.246402},
	url = {https://link.aps.org/doi/10.1103/PhysRevLett.115.246402}
}

@article{JYing2017,
	title = {Interplay of magnetism and superconductivity in the compressed {Fe-ladder} compound {BaFe$_{2}$Se$_{3}$}},
	author = {Ying, Jianjun and Lei, Hechang and Petrovic, Cedomir and Xiao, Yuming and Struzhkin, Viktor V.},
	journal = {Phys. Rev. B},
	volume = {95},
	issue = {24},
	pages = {241109},
	numpages = {5},
	year = {2017},
	month = {Jun},
	publisher = {American Physical Society},
	doi = {10.1103/PhysRevB.95.241109},
	url = {https://link.aps.org/doi/10.1103/PhysRevB.95.241109}
}

@article{Pratt2011,
	title = {{Incommensurate Spin-Density Wave Order in Electron-Doped {BaFe$_{2}$As$_{2}$} Superconductors}},
	author = {Pratt, D. K. and Kim, M. G. and Kreyssig, A. and Lee, Y. B. and Tucker, G. S. and Thaler, A. and Tian, W. and Zarestky, J. L. and Bud'ko, S. L. and Canfield, P. C. and Harmon, B. N. and Goldman, A. I. and McQueeney, R. J.},
	journal = {Phys. Rev. Lett.},
	volume = {106},
	issue = {25},
	pages = {257001},
	numpages = {4},
	year = {2011},
	month = {Jun},
	publisher = {American Physical Society},
	doi = {10.1103/PhysRevLett.106.257001},
	url = {https://link.aps.org/doi/10.1103/PhysRevLett.106.257001}
}

@article{Luo2012,
	title = {{Coexistence and Competition of the Short-Range Incommensurate Antiferromagnetic Order with the Superconducting State of {BaFe$_{2-x}$Ni$_{x}$As$_{2}$}}},
	author = {Luo, Huiqian and Zhang, Rui and Laver, Mark and Yamani, Zahra and Wang, Meng and Lu, Xingye and Wang, Miaoyin and Chen, Yanchao and Li, Shiliang and Chang, Sung and Lynn, Jeffrey W. and Dai, Pengcheng},
	journal = {Phys. Rev. Lett.},
	volume = {108},
	issue = {24},
	pages = {247002},
	numpages = {5},
	year = {2012},
	month = {Jun},
	publisher = {American Physical Society},
	doi = {10.1103/PhysRevLett.108.247002},
	url = {https://link.aps.org/doi/10.1103/PhysRevLett.108.247002}
}

@article{PValdivia2015,
	title = {Copper-substituted iron telluride: A phase diagram},
	author = {Valdivia, Patrick N. and Kim, Min Gyu and Forrest, Thomas R. and Xu, Zhijun and Wang, Meng and Wu, Hui and Harringer, Leland W. and Bourret-Courchesne, Edith D. and Birgeneau, Robert J.},
	journal = {Phys. Rev. B},
	volume = {91},
	issue = {22},
	pages = {224424},
	numpages = {14},
	year = {2015},
	month = {Jun},
	publisher = {American Physical Society},
	doi = {10.1103/PhysRevB.91.224424},
	url = {https://link.aps.org/doi/10.1103/PhysRevB.91.224424}
}

@article{HWang2012,
	doi = {10.1016/j.physleta.2012.10.028},
	url = {https://doi.org/10.1016/j.physleta.2012.10.028},
	year = {2012},
	month = nov,
	publisher = {Elsevier {BV}},
	volume = {376},
	number = {47-48},
	pages = {3645--3648},
	author = {Hangdong Wang and Chiheng Dong and Zujuan Li and Jinhu Yang and Qianhui Mao and Minghu Fang},
	title = {Evolution from antiferromagnetic order to spin-glass state in {Fe$_{1.05-x}$Cu$_{x}$Te} system},
	journal = {Physics Letters A}
}

@article{JWen2012,
	title = {Magnetic order tuned by {Cu} substitution in {Fe$_{1.1-z}$Cu$_{z}$Te}},
	author = {Wen, Jinsheng and Xu, Zhijun and Xu, Guangyong and Lumsden, M. D. and Valdivia, P. N. and Bourret-Courchesne, E. and Gu, Genda and Lee, Dung-Hai and Tranquada, J. M. and Birgeneau, R. J.},
	journal = {Phys. Rev. B},
	volume = {86},
	issue = {2},
	pages = {024401},
	numpages = {6},
	year = {2012},
	month = {Jul},
	publisher = {American Physical Society},
	doi = {10.1103/PhysRevB.86.024401},
	url = {https://link.aps.org/doi/10.1103/PhysRevB.86.024401}
}

@article{WWang2017,
	title = {Local breaking of fourfold rotational symmetry by short-range magnetic order in heavily overdoped {Ba(Fe$_{1-x}$Cu$_{x}$)$_{2}$As$_{2}$}},
	author = {Wang, Weiyi and Song, Yu and Hu, Ding and Li, Yu and Zhang, Rui and Harriger, L. W. and Tian, Wei and Cao, Huibo and Dai, Pengcheng},
	journal = {Phys. Rev. B},
	volume = {96},
	issue = {16},
	pages = {161106},
	numpages = {6},
	year = {2017},
	month = {Oct},
	publisher = {American Physical Society},
	doi = {10.1103/PhysRevB.96.161106},
	url = {https://link.aps.org/doi/10.1103/PhysRevB.96.161106}
}

@article{MGKim2015,
	title = {Spin dynamics near a putative antiferromagnetic quantum critical point in {Cu-substituted} {BaFe$_{2}$As$_{2}$} and its relation to high-temperature superconductivity},
	author = {Kim, M. G. and Wang, M. and Tucker, G. S. and Valdivia, P. N. and Abernathy, D. L. and Chi, Songxue and Christianson, A. D. and Aczel, A. A. and Hong, T. and Heitmann, T. W. and Ran, S. and Canfield, P. C. and Bourret-Courchesne, E. D. and Kreyssig, A. and Lee, D. H. and Goldman, A. I. and McQueeney, R. J. and Birgeneau, R. J.},
	journal = {Phys. Rev. B},
	volume = {92},
	issue = {21},
	pages = {214404},
	numpages = {10},
	year = {2015},
	month = {Dec},
	publisher = {American Physical Society},
	doi = {10.1103/PhysRevB.92.214404},
	url = {https://link.aps.org/doi/10.1103/PhysRevB.92.214404}
}

@article{YXin2020,
	title = {Stripe antiferromagnetism and disorder in the Mott insulator {NaFe$_{1-x}$Cu$_{x}$As} $(x\ensuremath{\lesssim}0.5)$},
	author = {Xin, Yizhou and Stolt, Ingrid and Song, Yu and Dai, Pengcheng and Halperin, W. P.},
	journal = {Phys. Rev. B},
	volume = {101},
	issue = {6},
	pages = {064410},
	numpages = {8},
	year = {2020},
	month = {Feb},
	publisher = {American Physical Society},
	doi = {10.1103/PhysRevB.101.064410},
	url = {https://link.aps.org/doi/10.1103/PhysRevB.101.064410}
}

@article{ACharnukha2017,
	title = {Correlation-driven metal-insulator transition in proximity to an iron-based superconductor},
	author = {Charnukha, A. and Yin, Z. P. and Song, Y. and Cao, C. D. and Dai, Pengcheng and Haule, K. and Kotliar, G. and Basov, D. N.},
	journal = {Phys. Rev. B},
	volume = {96},
	issue = {19},
	pages = {195121},
	numpages = {8},
	year = {2017},
	month = {Nov},
	publisher = {American Physical Society},
	doi = {10.1103/PhysRevB.96.195121},
	url = {https://link.aps.org/doi/10.1103/PhysRevB.96.195121}
}

@article{Song2016,
	doi = {10.1038/ncomms13879},
	url = {https://doi.org/10.1038/ncomms13879},
	year = {2016},
	month = dec,
	publisher = {Springer Science and Business Media {LLC}},
	volume = {7},
	number = {1},
	pages = {13879},
	author = {Yu Song and Zahra Yamani and Chongde Cao and Yu Li and Chenglin Zhang and Justin S. Chen and Qingzhen Huang and Hui Wu and Jing Tao and Yimei Zhu and Wei Tian and Songxue Chi and Huibo Cao and Yao-Bo Huang and Marcus Dantz and Thorsten Schmitt and Rong Yu and Andriy H. Nevidomskyy and Emilia Morosan and Qimiao Si and Pengcheng Dai},
	title = {A Mott insulator continuously connected to iron pnictide superconductors},
	journal = {Nature Communications}
}

@article{CEMatt2016,
	title = {{{NaFe$_{0.56}$Cu$_{0.44}$As}: A Pnictide Insulating Phase Induced by On-Site Coulomb Interaction}},
	author = {Matt, C. E. and Xu, N. and Lv, Baiqing and Ma, Junzhang and Bisti, F. and Park, J. and Shang, T. and Cao, Chongde and Song, Yu and Nevidomskyy, Andriy H. and Dai, Pengcheng and Patthey, L. and Plumb, N. C. and Radovic, M. and Mesot, J. and Shi, M.},
	journal = {Phys. Rev. Lett.},
	volume = {117},
	issue = {9},
	pages = {097001},
	numpages = {6},
	year = {2016},
	month = {Aug},
	publisher = {American Physical Society},
	doi = {10.1103/PhysRevLett.117.097001},
	url = {https://link.aps.org/doi/10.1103/PhysRevLett.117.097001}
}

@article{CYe2015,
	title = {{Strong Similarities between the Local Electronic Structure of Insulating Iron Pnictide and Lightly Doped Cuprate}},
	author = {Ye, Cun and Ruan, Wei and Cai, Peng and Li, Xintong and Wang, Aifeng and Chen, Xianhui and Wang, Yayu},
	journal = {Phys. Rev. X},
	volume = {5},
	issue = {2},
	pages = {021013},
	numpages = {6},
	year = {2015},
	month = {Apr},
	publisher = {American Physical Society},
	doi = {10.1103/PhysRevX.5.021013},
	url = {https://link.aps.org/doi/10.1103/PhysRevX.5.021013}
}

@article{YJYan2013,
	title = {Structural, magnetic, and electronic transport properties of hole-doped {SrFe$_{2-x}$Cu$_{x}$As$_{2}$} single crystals},
	author = {Yan, Y. J. and Cheng, P. and Ying, J. J. and Luo, X. G. and Chen, F. and Zou, H. Y. and Wang, A. F. and Ye, G. J. and Xiang, Z. J. and Ma, J. Q. and Chen, X. H.},
	journal = {Phys. Rev. B},
	volume = {87},
	issue = {7},
	pages = {075105},
	numpages = {5},
	year = {2013},
	month = {Feb},
	publisher = {American Physical Society},
	doi = {10.1103/PhysRevB.87.075105},
	url = {https://link.aps.org/doi/10.1103/PhysRevB.87.075105}
}

@article{STCui2013,
	title = {{ARPES study of the effect of Cu substitution on the electronic structure of {NaFeAs}}},
	author = {Cui, S. T. and Kong, S. and Ju, S. L. and Wu, P. and Wang, A. F. and Luo, X. G. and Chen, X. H. and Zhang, G. B. and Sun, Z.},
	journal = {Phys. Rev. B},
	volume = {88},
	issue = {24},
	pages = {245112},
	numpages = {7},
	year = {2013},
	month = {Dec},
	publisher = {American Physical Society},
	doi = {10.1103/PhysRevB.88.245112},
	url = {https://link.aps.org/doi/10.1103/PhysRevB.88.245112}
}

@article{AFWang2013,
	title = {Phase diagram and physical properties of {NaFe$_{1-x}$Cu$_{x}$As} single crystals},
	author = {Wang, A. F. and Lin, J. J. and Cheng, P. and Ye, G. J. and Chen, F. and Ma, J. Q. and Lu, X. F. and Lei, B. and Luo, X. G. and Chen, X. H.},
	journal = {Phys. Rev. B},
	volume = {88},
	issue = {9},
	pages = {094516},
	numpages = {9},
	year = {2013},
	month = {Sep},
	publisher = {American Physical Society},
	doi = {10.1103/PhysRevB.88.094516},
	url = {https://link.aps.org/doi/10.1103/PhysRevB.88.094516}
}

@article{NNi2010,
	title = {Temperature versus doping phase diagrams for {Ba(Fe$_{1-x}$TM$_{x}$)$_{2}$As$_{2}$} {(TM = Ni, Cu, Cu/Co)} single crystals},
	author = {Ni, N. and Thaler, A. and Yan, J. Q. and Kracher, A. and Colombier, E. and Bud'ko, S. L. and Canfield, P. C. and Hannahs, S. T.},
	journal = {Phys. Rev. B},
	volume = {82},
	issue = {2},
	pages = {024519},
	numpages = {16},
	year = {2010},
	month = {Jul},
	publisher = {American Physical Society},
	doi = {10.1103/PhysRevB.82.024519},
	url = {https://link.aps.org/doi/10.1103/PhysRevB.82.024519}
}

@article{Ideta2013,
	title = {{Dependence of Carrier Doping on the Impurity Potential in Transition-Metal-Substituted FeAs-Based Superconductors}},
	author = {Ideta, S. and Yoshida, T. and Nishi, I. and Fujimori, A. and Kotani, Y. and Ono, K. and Nakashima, Y. and Yamaichi, S. and Sasagawa, T. and Nakajima, M. and Kihou, K. and Tomioka, Y. and Lee, C. H. and Iyo, A. and Eisaki, H. and Ito, T. and Uchida, S. and Arita, R.},
	journal = {Phys. Rev. Lett.},
	volume = {110},
	issue = {10},
	pages = {107007},
	numpages = {5},
	year = {2013},
	month = {Mar},
	publisher = {American Physical Society},
	doi = {10.1103/PhysRevLett.110.107007},
	url = {https://link.aps.org/doi/10.1103/PhysRevLett.110.107007}
}

@article{MGKim2012,
	title = {{Effects of Transition Metal Substitutions on the Incommensurability and Spin Fluctuations in {BaFe$_{2}$As$_{2}$} by Elastic and Inelastic Neutron Scattering}},
	author = {Kim, M. G. and Lamsal, J. and Heitmann, T. W. and Tucker, G. S. and Pratt, D. K. and Khan, S. N. and Lee, Y. B. and Alam, A. and Thaler, A. and Ni, N. and Ran, S. and Bud'ko, S. L. and Marty, K. J. and Lumsden, M. D. and Canfield, P. C. and Harmon, B. N. and Johnson, D. D. and Kreyssig, A. and McQueeney, R. J. and Goldman, A. I.},
	journal = {Phys. Rev. Lett.},
	volume = {109},
	issue = {16},
	pages = {167003},
	numpages = {5},
	year = {2012},
	month = {Oct},
	publisher = {American Physical Society},
	doi = {10.1103/PhysRevLett.109.167003},
	url = {https://link.aps.org/doi/10.1103/PhysRevLett.109.167003}
}

@article{Canfield2010,
	doi = {10.1146/annurev-conmatphys-070909-104041},
	url = {https://doi.org/10.1146/annurev-conmatphys-070909-104041},
	year = {2010},
	month = aug,
	publisher = {Annual Reviews},
	volume = {1},
	number = {1},
	pages = {27--50},
	author = {Paul C. Canfield and Sergey L. Bud{\textquotesingle}ko},
	title = {{{FeAs}-Based Superconductivity: A Case Study of the Effects of Transition Metal Doping on {BaFe$_{2}$As$_{2}$}}},
	journal = {Annual Review of Condensed Matter Physics}
}

@article{Wen2011,
	doi = {10.1146/annurev-conmatphys-062910-140518},
	url = {https://doi.org/10.1146/annurev-conmatphys-062910-140518},
	year = {2011},
	month = mar,
	publisher = {Annual Reviews},
	volume = {2},
	number = {1},
	pages = {121--140},
	author = {Hai-Hu Wen and Shiliang Li},
	title = {{Materials and Novel Superconductivity in Iron Pnictide Superconductors}},
	journal = {Annual Review of Condensed Matter Physics}
}

@article{Scalapino_RMP,
  title = {A common thread: The pairing interaction for unconventional superconductors},
  author = {Scalapino, D. J.},
  journal = {Rev. Mod. Phys.},
  volume = {84},
  issue = {4},
  pages = {1383--1417},
  numpages = {0},
  year = {2012},
  month = {Oct},
  publisher = {American Physical Society},
  doi = {10.1103/RevModPhys.84.1383},
  url = {https://link.aps.org/doi/10.1103/RevModPhys.84.1383}
}

@article{Dai_RMP,
	title = {Antiferromagnetic order and spin dynamics in iron-based superconductors},
	author = {Dai, Pengcheng},
	journal = {Rev. Mod. Phys.},
	volume = {87},
	issue = {3},
	pages = {855--896},
	numpages = {42},
	year = {2015},
	month = {Aug},
	publisher = {American Physical Society},
	doi = {10.1103/RevModPhys.87.855},
	url = {https://link.aps.org/doi/10.1103/RevModPhys.87.855}
}

@article{Stewart_RMP,
	title = {Superconductivity in iron compounds},
	author = {Stewart, G. R.},
	journal = {Rev. Mod. Phys.},
	volume = {83},
	issue = {4},
	pages = {1589--1652},
	numpages = {0},
	year = {2011},
	month = {Dec},
	publisher = {American Physical Society},
	doi = {10.1103/RevModPhys.83.1589},
	url = {https://link.aps.org/doi/10.1103/RevModPhys.83.1589}
}

@article{Tranquada_JPCM,
	doi = {10.1088/1361-648x/ab3b3b},
	url = {https://doi.org/10.1088/1361-648x/ab3b3b},
	year = 2020,
	month = {jun},
	publisher = {{IOP} Publishing},
	volume = {32},
	number = {37},
	pages = {374003},
	author = {J M Tranquada and Guangyong Xu and I A Zaliznyak},
	title = {Magnetism and superconductivity in {Fe$_{1+y}$Te$_{1-x}$Se$_{x}$}},
	journal = {Journal of Physics: Condensed Matter}
}

@article{Singh2008,
	title = {{Density Functional Study of {LaFeAsO$_{1-x}$F$_{x}$}: A Low Carrier Density Superconductor Near Itinerant Magnetism}},
	author = {Singh, D. J. and Du, M.-H.},
	journal = {Phys. Rev. Lett.},
	volume = {100},
	issue = {23},
	pages = {237003},
	numpages = {4},
	year = {2008},
	month = {Jun},
	publisher = {American Physical Society},
	doi = {10.1103/PhysRevLett.100.237003},
	url = {https://link.aps.org/doi/10.1103/PhysRevLett.100.237003}
}

@article{Mazin2010,
	doi = {10.1038/nature08914},
	url = {https://doi.org/10.1038/nature08914},
	year = {2010},
	month = mar,
	publisher = {Springer Science and Business Media {LLC}},
	volume = {464},
	number = {7286},
	pages = {183--186},
	author = {Igor I. Mazin},
	title = {Superconductivity gets an iron boost},
	journal = {Nature}
}

@article{Si2008,
	title = {{Strong Correlations and Magnetic Frustration in the High $\textit{T}$$_{c}$ Iron Pnictides}},
	author = {Si, Qimiao and Abrahams, Elihu},
	journal = {Phys. Rev. Lett.},
	volume = {101},
	issue = {7},
	pages = {076401},
	numpages = {4},
	year = {2008},
	month = {Aug},
	publisher = {American Physical Society},
	doi = {10.1103/PhysRevLett.101.076401},
	url = {https://link.aps.org/doi/10.1103/PhysRevLett.101.076401}
}

@article{Yin2010,
	title = {{Unified Picture for Magnetic Correlations in Iron-Based Superconductors}},
	author = {Yin, Wei-Guo and Lee, Chi-Cheng and Ku, Wei},
	journal = {Phys. Rev. Lett.},
	volume = {105},
	issue = {10},
	pages = {107004},
	numpages = {4},
	year = {2010},
	month = {Sep},
	publisher = {American Physical Society},
	doi = {10.1103/PhysRevLett.105.107004},
	url = {https://link.aps.org/doi/10.1103/PhysRevLett.105.107004}
}

@article{WBao2009,
	title = {{Tunable ($\ensuremath{\delta}\ensuremath{\pi}$, $\ensuremath{\delta}\ensuremath{\pi}$)-Type Antiferromagnetic Order in $\ensuremath{\alpha}$-{Fe(Te,Se)} Superconductors}},
	author = {Bao, Wei and Qiu, Y. and Huang, Q. and Green, M. A. and Zajdel, P. and Fitzsimmons, M. R. and Zhernenkov, M. and Chang, S. and Fang, Minghu and Qian, B. and Vehstedt, E. K. and Yang, Jinhu and Pham, H. M. and Spinu, L. and Mao, Z. Q.},
	journal = {Phys. Rev. Lett.},
	volume = {102},
	issue = {24},
	pages = {247001},
	numpages = {4},
	year = {2009},
	month = {Jun},
	publisher = {American Physical Society},
	doi = {10.1103/PhysRevLett.102.247001},
	url = {https://link.aps.org/doi/10.1103/PhysRevLett.102.247001}
}

@article{SLi2009,
	title = {First-order magnetic and structural phase transitions in {Fe$_{1+y}$Se$_{x}$Te$_{1-x}$}},
	author = {Li, Shiliang and de la Cruz, Clarina and Huang, Q. and Chen, Y. and Lynn, J. W. and Hu, Jiangping and Huang, Yi-Lin and Hsu, Fong-Chi and Yeh, Kuo-Wei and Wu, Maw-Kuen and Dai, Pengcheng},
	journal = {Phys. Rev. B},
	volume = {79},
	issue = {5},
	pages = {054503},
	numpages = {7},
	year = {2009},
	month = {Feb},
	publisher = {American Physical Society},
	doi = {10.1103/PhysRevB.79.054503},
	url = {https://link.aps.org/doi/10.1103/PhysRevB.79.054503}
}
\end{document}